\documentclass[aps,pra,twocolumn,superscriptaddress,nofootinbib,floatfix]{revtex4-2}

\usepackage{amsmath,amssymb,mathtools,bm}
\usepackage{booktabs,array,xcolor}
\usepackage{physics}
\usepackage{graphicx}
\usepackage{siunitx}
\usepackage{dblfloatfix}
\usepackage[skip=2pt,font=footnotesize]{caption}
\usepackage{subcaption}
\usepackage{ragged2e}
\usepackage[normalem]{ulem}
\usepackage[colorlinks=true,linkcolor=blue,citecolor=blue,urlcolor=blue]{hyperref}

\newcommand{\eps}{\varepsilon}
\newcommand{\al}{\alpha}

\newcommand{\ii}{\mathrm{i}}
\newcommand{\CP}{\mathrm{CP}}
\newcommand{\Order}{\mathcal{O}}

\def\be{ \begin{equation} }
\def\ee{ \end{equation} }
\def\bse{ \begin{subequations} }
\def\ese{ \end{subequations} }

\begin{document}

\title{Universal $\pi/2$ composite pulses}

\author{Hristo G. Tonchev}
\affiliation{Center for Quantum Technologies, Department of Physics, Sofia University,
James Bourchier 5 blvd., 1164 Sofia, Bulgaria}
\affiliation{Institute of Solid State Physics, Bulgarian Academy of Sciences, 72 Tsarigradsko chauss\'{e}e, 1784 Sofia, Bulgaria}
\author{Peter Chernev}
\affiliation{Center for Quantum Technologies, Department of Physics, Sofia University,
James Bourchier 5 blvd., 1164 Sofia, Bulgaria}
\author{Andon A. Rangelov}
\affiliation{Center for Quantum Technologies, Department of Physics, Sofia University,
James Bourchier 5 blvd., 1164 Sofia, Bulgaria}
\author{Nikolay V. Vitanov}
\affiliation{Center for Quantum Technologies, Department of Physics, Sofia University,
James Bourchier 5 blvd., 1164 Sofia, Bulgaria}

\date{\today}

\begin{abstract}
Composite pulses replace a single control pulse with a phase-controlled sequence designed to suppress systematic errors in one or more experimental parameters. We extend the universal composite-pulse construction of Genov et al. [Phys. Rev. Lett. \textbf{113}, 043001 (2014)] from complete population inversion to equal-population transfer ($P=1/2$). Each sequence consists of identical nominal $\pi/2$ pulses with only their relative phases varied. Within a common SU(2) primitive, the sequences suppress arbitrary coherent systematic errors shared by all constituent pulses (including amplitude, detuning, chirp, and pulse-shape imperfections) by canceling all Taylor coefficients of the transition probability in the two error parameters up to a prescribed total order. We construct unrestricted sequences up to fifth order (4, 7, 11, 16, and 22 pulses) and odd palindromic sequences up to fourth order (5, 9, 13, and 19 pulses). Among solutions sharing the same cancellation order, we compare two secondary selection criteria: one selects the smallest leading-coefficient root-mean-square (RMS) magnitude found to suppress the local error near the ideal point, and the other selects the largest low-population-error area found satisfying $|P-1/2|<10^{-4}$ inside a reference disk in the error parameters. Representative sequences from all three families are implemented on the 20-qubit IQM Garnet superconducting quantum processor and demonstrate greatly enhanced tolerance to Rabi-frequency and detuning errors.
\end{abstract}

\maketitle

\section{Introduction}

Composite pulses (CPs) replace a single control pulse by a sequence of pulses with well-defined phases whose net evolution is less sensitive to systematic imperfections \cite{Levitt79,Freeman80,Levitt86,Freeman97,Tycko1,Tycko2,Wimperis}. 
They are widely used to compensate pulse-area errors, detuning errors, or both and to engineer broadband, narrowband, and passband excitation profiles \cite{Shaka1,Shaka2,Ivanov,Torosov,Torosov2,Torosov3}. Composite rotations have also become a standard route to robust single-qubit gates and arbitrarily accurate control \cite{Cummins2003,Brown2004,Low2014,Low2016,Gevorgyan2021}. Their usefulness is greatest when the dominant control errors are coherent and systematic over the sequence duration, although suppression of low-frequency time-dependent control noise has also been demonstrated~\cite{Kabytayev_2014}.

The universal SU(2) construction of Genov \textit{et al.} \cite{Genov2014,Genov2020} removes the need to optimize against a particular Hamiltonian. 
Each constituent pulse is represented by the same unknown SU(2) propagator, while only its externally imposed phase is varied. 
The combined action of the composite phases can then cancel the response to the unknown propagator parameters, making the sequence insensitive, to a given order, to any coherent systematic error common to all pulses. This universality is restricted to the SU(2) primitive and does not cover leakage, decoherence, or stochastic noise. 

Previous universal constructions addressed different targets: nominal $\pi$ primitives were used for robust population inversion~\cite{Genov2014,Genov2020} as well as tunable phase gates~\cite{chernev2026}, while recent work related five-pulse $X$-gate sequences to the universal sequences U5a and U5b~\cite{tonchev2026}. Here we instead target equal-population transfer ($P=1/2$) from a basis state using identical nominal $\pi/2$ primitives. Leaving the output relative phase unconstrained defines \textit{variable rotations}~\cite{Torosov2019var,Torosov2}, which require fewer constraints and shorter sequences than full constant-rotation $\pi/2$ unitaries. Related numerical methods have also optimized composite pulses for arbitrary population transfer and superposition preparation over prescribed error domains~\cite{Wu2023,Shi2024}.

Such phase-insensitive sequences apply directly whenever only the $50:50$ splitting ratio enters the measurement: examples include projective $Z$-basis sampling and quantum random-number generation~\cite{HerreroCollantes2017}, readout calibration across inhomogeneous qubit arrays, magnitude-mode or phase-cycled ensemble excitation in NMR~\cite{Levitt86,Freeman97,Wimperis}, and population beam splitters in atomic or optical two-level platforms~\cite{Dunning2014,Alrifai2021}. By contrast, phase-sensitive protocols such as Ramsey interferometry or fixed-axis $\pi/2$ logic gates require the output relative phase to be stabilized as an additional constraint~\cite{Cummins2003,Low2016,Gevorgyan2021,tonchev2025}.

For universal CPs the natural design is to use identical pulses.
Using different durations, amplitudes or detunings, as done earlier for other types of sequences, would mean having information about the Hamiltonian or introducing additional sets of error parameters. This separates universal sequences from standard NMR and other Hamiltonian-specific $\pi/2$ CPs, whose phases are derived for a particular error model, typically pulse-area and off-resonance errors, and often use varying pulse areas or detunings~\cite{Levitt86,Wimperis,Cummins2003,Torosov2,Wu2023}. Because neither an error model nor a pulse envelope enters our derivation, the resulting universal phase lists apply without reoptimization to different physical systems and drives.

Our central result is three families of composite sequences that compensate unknown errors in the two universal error parameters of the propagator $(\varepsilon,\alpha)$, where $\varepsilon$ is the primitive transition-probability error and $\alpha$ is its diagonal Cayley-Klein phase. Near a resonant real-drive primitive these are predominantly associated with amplitude and detuning errors, respectively.
Requiring all probability coefficients of total degree up to $r$ to vanish gives, by condition counting, unrestricted sequences of natural lengths $N=4,7,11,16,22$ for $r=1,2,3,4,5$. 
If the phase list is constrained to be symmetric, or palindromic, odd powers of $\alpha$ vanish identically and the natural lengths become $N=5,9,13,19$.
The asymmetric construction uses fewer primitive pulses; the palindromic construction instead guarantees an exactly symmetric probability landscape under $\alpha\rightarrow-\alpha$, and, for pulse models with $\varepsilon$ even and $\alpha$ odd in detuning, with respect to the detuning sign.

Complete local order does not by itself determine performance over a finite error domain. 
Nonlinear phase equations can possess multiple roots, and sequences longer than the natural length retain continuous phase freedom.

We therefore compare two secondary selection criteria among solutions satisfying the same exact derivative conditions. The first minimizes the RMS magnitude of the leading nonzero Taylor coefficients, which suppresses the error near the ideal point. The second is a finite-domain selection criterion that retains the candidate with the largest accepted area found satisfying $|P-1/2|<10^{-4}$ inside the disk $\varepsilon^2+\alpha^2\leq 0.2^2$, which bounds the combined error magnitude and assigns equal angular weight in $(\varepsilon,\alpha)$. We choose a radius of $R=0.2$ and threshold $\tau=10^{-4}$ as one reference design specification rather than a unique universal choice. The threshold matches the conventional $10^{-4}$ error scale used in fault-tolerant quantum control and composite-pulse design~\cite{Dennis2002,Torosov3}. In both selections, the prescribed lower-order derivatives are cancelled exactly, ensuring zero error at the ideal point.

We label the sequences UVH$N$s (odd palindromic), UVH$N$a (unrestricted, RMS-selected), and UVH$N$d (unrestricted, disk-area-selected), where $N$ is the number of pulses and UVH stands for ``Universal Variable Hadamard.'' Finally, we test representative sequences of each family on the IQM Garnet quantum processor. 
The hardware data establish compatibility of the phase-programmed sequences with native superconducting-qubit pulses shaped by DRAG (derivative removal by adiabatic gate). The code and data needed to reproduce the theoretical results and reanalyze the experimental results presented in this paper are available at \cite{github_repo}.

\section{SU(2) model for universal $\pi/2$ sequences}
\label{sec:pulse model}

\subsection{The SU(2) model}
\label{subsec:su2-model}

Generalizing Refs.~\cite{Genov2014,Genov2020}, we write the propagator of an imperfect primitive intended to produce half population transfer as
\begin{equation}
U(\varepsilon,\alpha,\beta)=
\begin{pmatrix}
\sqrt{\frac12-\varepsilon}\, e^{i\alpha} & -i\sqrt{\frac12+\varepsilon}\, e^{i\beta}\\
-i\sqrt{\frac12+\varepsilon}\, e^{-i\beta} & \sqrt{\frac12-\varepsilon}\, e^{-i\alpha}
\end{pmatrix}.
\label{eq:genovU}
\end{equation}
A programmed phase shift $\phi$ changes the off-diagonal phase according to $\beta\rightarrow\beta+\phi$.
With $Z_\phi=\exp(i\phi\sigma_z/2)$, this means $U_\phi=Z_\phi U Z_\phi^\dagger$. This phase covariance is the key control assumption. It holds for the usual rotating-wave drive model and for exact frame conjugation. A common value of $\beta$ for all pulses, even when it depends on the systematic errors, corresponds to an overall azimuthal frame rotation and drops out of the transition probability. We therefore set $\beta=0$ and use only the relative control phases $\{\phi_k\}$. 

Here $\varepsilon$ is the transition-probability error of the primitive, and $\alpha$ and $\beta$ are the phases of its Cayley-Klein parameters. The ideal half-transfer point is
\begin{equation}
(\varepsilon_0,\alpha_0)=(0,0).
\label{eq:design_point}
\end{equation}
We assume that the same unknown values of $\varepsilon$ and $\alpha$ apply to every constituent pulse during one sequence.
Although the primitive transition probability equals $1/2$ for $\varepsilon=0$ at any $\alpha$, its diagonal phase affects the interference between constituent pulses. We therefore expand about the nominal resonant primitive, for which $\alpha=0$. The construction assumes that (i) every pulse has the same propagator, Eq.~\eqref{eq:genovU}; (ii) a programmed phase enters only as in Eq.~\eqref{eq:genovU}, as for ideal virtual-$Z$ frame updates within the rotating-wave approximation; and (iii) the system starts in a basis state and stays in the qubit subspace. Section~\ref{sec: experiment} shows that the sequences remain effective when assumptions (i) and (iii) hold only approximately.

For $N$ pulses (primitives) the composite propagator is
\begin{equation}
U_{\mathrm{CP}}(\varepsilon,\alpha;\bm\phi)=U_{\phi_N}\cdots U_{\phi_2}U_{\phi_1},
\label{eq:Ucp_product}
\end{equation}
where $\bm\phi=(\phi_1,\ldots,\phi_N)$ and the reference phase is fixed as $\phi_1=0$. 
In various hardware platforms (e.g., transmons~\cite{Koch07}, semiconductor spin qubits~\cite{Loss98}, trapped ions~\cite{Cirac95}, neutral atoms~\cite{Saffman10}, and NMR~\cite{Cory97, Chuang98}), virtual-$Z$ control has been successfully demonstrated~\cite{McKay2017, Kanaar24, Xue22, Egan2021, Knill_2008, Evered23, Long25, Jones11}. In these systems, phase changes are implemented as frame updates, so they add essentially no pulse duration and require no additional control fields. Their accuracy is limited only by the phase reference of the control electronics.
Phase-only composite sequences are therefore well suited to such platforms.

We derive the universal composite sequences below by canceling derivatives of the transition probability with respect to $\varepsilon$ and $\alpha$ at the ideal point $(\varepsilon_0,\alpha_0)=(0,0)$. These are propagator parameters, rather than physical control parameters, which are contained in the possibly time-dependent Rabi frequency amplitude $\Omega_0$, duration $T$ and the static $\Delta_0$ and time-dependent parts of the detuning. 
The map from the control parameters to $(\varepsilon,\alpha)$ depends on the time dependence of the Rabi frequency and detuning.
Landscapes in $(\varepsilon,\alpha)$ therefore map differently onto physical-parameter landscapes for different pulse shapes, but there is a common feature: for a real drive, the origin $(0,0)$ in the parameter space $(\varepsilon,\alpha)$ corresponds to a pulse of area $\pi/2$ at zero detuning.

For smooth pulse shapes, a small static detuning generally produces $\alpha=O(\Delta_0)$, and a weak time-dependent detuning or chirp likewise produces a linear contribution unless an additional symmetry or cancellation condition removes it. Pure amplitude scaling on resonance does not generate $\alpha$.
For a real drive with static detuning, the leading probability error near a resonant $\pi/2$ pulse is linear in fractional amplitude error and quadratic in detuning.
The coefficients depend on the pulse shape.
Details are presented in Appendix \ref{appendix:map}.

We consider two classes of universal $\pi/2$ sequences, asymmetric (unrestricted) and symmetric (palindromic).
Palindromicity is an optional structural constraint,
\begin{equation}
\phi_k=\phi_{N-k+1},\quad k=1,2,\ldots,N.
\label{eq:symmetry}
\end{equation}
The benefit of the symmetry is easy to see from the propagator property
\begin{equation}
U_{\phi}(\varepsilon,-\alpha)=\sigma_x U_{\phi}^{T}(\varepsilon,\alpha)\sigma_x.
\end{equation}
Transposition reverses the pulse order. For a palindromic phase list the reversed product is identical to the original one, which gives
\begin{equation}
P_N(\varepsilon,-\alpha)=P_N(\varepsilon,\alpha).
\label{eq:palindromic-probability}
\end{equation}
Every probability coefficient containing an odd power of $\alpha$ therefore vanishes identically. This symmetry is valuable for systematic detuning errors, but it reduces the number of independent control phases and consequently increases the natural pulse count required at a given complete cancellation order compared with unrestricted sequences.

\subsection{Complete cancellation order and sequence hierarchies}
\label{sec:balance_metric}

The optimization target is the transition probability
\begin{equation}
P_N(\varepsilon,\alpha)=\left|\left(U_{\mathrm{CP}}\right)_{21}\right|^2,
\end{equation}
and we quantify deviation from equal populations by
\begin{equation}
\Delta P(\varepsilon,\alpha)=\left|\tfrac12-P_N(\varepsilon,\alpha)\right|.
\label{eq:delta_bal}
\end{equation}

Cancellation conditions are imposed directly on $P_N$. We write
\bse
\begin{align}
P_N(\varepsilon,\alpha)
&=C_0^{(N)}+\sum_{m+n\geq1}C_{m,n}^{(N)}
\varepsilon^m\alpha^n, \\
C_{m,n}^{(N)}
&=\frac{1}{m!n!}
\left.\frac{\partial^{m+n}P_N}
{\partial\varepsilon^m\partial\alpha^n}\right|_{0,0}.
\label{eq:main-taylor-coeff}
\end{align}
\ese
The coefficients can be generated without repeated symbolic expansion of the
full matrix product. Expand one phase-shifted primitive as
\bse
\begin{align}
U_\phi(\varepsilon,\alpha)
&=\sum_{m,n\geq0}u_\phi^{[m,n]}
\varepsilon^m\alpha^n,\\
u_\phi^{[m,n]}
&=\frac{1}{m!n!}
\left.\frac{\partial^{m+n}U_\phi}
{\partial\varepsilon^m\partial\alpha^n}\right|_{0,0}.
\label{eq:single-pulse-series-main}
\end{align}
\ese
If
$Q_k=U_{\phi_k}\cdots U_{\phi_1}
=\sum_{m,n\geq0}q_k^{[m,n]}\varepsilon^m\alpha^n$
and $Q_0=I$, ordinary bivariate polynomial multiplication gives
\begin{equation}
q_k^{[m,n]}=
\sum_{p=0}^{m}\sum_{q=0}^{n}
u_{\phi_k}^{[p,q]}q_{k-1}^{[m-p,n-q]}.
\label{eq:matrix-recursion-main}
\end{equation}
Writing $(Q_N)_{21}=\sum_{m,n}a_{mn}\varepsilon^m\alpha^n$, the probability
coefficients follow from
\begin{equation}
C_{m,n}^{(N)}=
\sum_{p=0}^{m}\sum_{q=0}^{n}a_{pq}a_{m-p,n-q}^{*}.
\label{eq:probability-recursion-main}
\end{equation}
Equations~\eqref{eq:single-pulse-series-main}--\eqref{eq:probability-recursion-main}
therefore provide a direct construction of every constraint used below.
Complete compensation through total order $r$ is defined by
\begin{equation}
C_0^{(N)}=\tfrac12,\quad C_{m,n}^{(N)}=0\quad (1\leq m+n\leq r).
\label{eq:main-complete-order}
\end{equation}
Thus every mixed monomial is included. Complete second order cancels $\varepsilon^2$, $\varepsilon\alpha$, and $\alpha^2$ in addition to the linear terms; complete third order also cancels all four cubic monomials. 

Imposing the conditions on $P_N$ itself, rather than on a single propagator
element, distinguishes the present problem from universal population inversion
($P = 1$)~\cite{Genov2014,Genov2020}. For a $\pi$ primitive, the diagonal
element $U_{11}$ vanishes at the ideal point for every $\alpha$, so $\alpha$
enters only through this small element and need not itself be small. Moreover,
$P = 1$ is a maximum and $1 - P_N = |(U_{\text{CP}})_{11}|^2$, so a residual $(U_{\text{CP}})_{11}$ of order $k$ gives an infidelity of order $2k$. Neither
property holds at $P = 1/2$. Both elements of the primitive have modulus close
to $1/\sqrt{2}$, so a change in $\alpha$ perturbs the propagator at first order
even when $\varepsilon = 0$, and $P_N - 1/2$ is linear, not quadratic, in the amplitude deviations. Every monomial $\varepsilon^m \alpha^n$ must therefore be
canceled in $P_N$ directly, which gives the condition count derived below.

For an unrestricted sequence, $\phi_1=0$ leaves $N-1$ free phases. The number of scalar conditions, including the target equation, is
\begin{equation}
K_a(r)=\frac{(r+1) (r+2)}{2}.
\label{eq:main-un-count}
\end{equation}
Matching the $N-1$ free phases to $K_a(r)$ gives the nominal unrestricted pulse counts $N_a=K_a(r)+1=4,7,11,16,22$ for $r=1,\dots,5$. For an odd palindromic sequence of length $N=2M+1$, the $M$ independent phases need only satisfy the even-in-$\alpha$ conditions, whose count is
\begin{equation}
K_s(2s)=(s+1)^2, \qquad K_s(2s+1)=(s+1)(s+2),
\label{eq:main-pal-count}
\end{equation}
yielding $K_s=2,4,6,9$ and corresponding lengths $N_s=2K_s+1=5,9,13,19$ for $r=1,2,3,4$ (Table~\ref{tab:hierarchy}); we construct the palindromic hierarchy through $r=4$. These parameter counts determine the regular hierarchies, though counting alone does not rule out exceptional shorter solutions.

\begin{table}[t]
\caption{Condition-counting hierarchy. The quoted lengths are natural
exactly parameterized lengths. Parentheses mark a length given by counting but not constructed here.}
\label{tab:hierarchy}
\begin{tabular}{cclcc}
\toprule
Order $r$ & Error Order & Monomials cancelled
& $N_a$ & $N_s$\\
\midrule
0 & $\Order(1)$ & target only & 1 & 1\\
1 & $\Order(2)$ & $\eps,\al$ & 4 & 5\\
2 & $\Order(3)$ & $+\eps^2,\eps\al,\al^2$ & 7 & 9\\
3 & $\Order(4)$ &
$+\eps^3,\eps^2\al,\eps\al^2,\al^3$ & 11 & 13\\
4 & $\Order(5)$ &
$+\eps^4,\eps^3\al,\eps^2\al^2,\eps\al^3,\al^4$ & 16 & 19\\
5 & $\mathcal{O}(6)$ & $+\varepsilon^5, \varepsilon^4\alpha, \varepsilon^3\alpha^2, \varepsilon^2\alpha^3, \varepsilon\alpha^4, \alpha^5$ & 22 & (25) \\
\bottomrule
\end{tabular}
\end{table}

Explicitly, the unrestricted systems through fourth order are obtained by
successively adjoining
\bse\label{eq:unrestricted-systems-main}
\begin{align}
\mathcal F_a^{(1)}&=(C_0-1/2,C_{10},C_{01}),\\
\mathcal F_a^{(2)}&=(\mathcal F_a^{(1)},C_{20},C_{11},C_{02}),\\
\mathcal F_a^{(3)}&=(\mathcal F_a^{(2)},C_{30},C_{21},C_{12},C_{03}),\\
\mathcal F_a^{(4)}&=(\mathcal F_a^{(3)},C_{40},C_{31},C_{22},C_{13},C_{04}),
\end{align}
\ese
and setting every entry to zero. For a palindromic phase list, all coefficients
with odd second index vanish identically, so the corresponding reduced systems
are
\bse
\label{eq:palindromic-systems-main}
\begin{align}
\mathcal F_s^{(1)}&=(C_0-1/2,C_{10}), \\
\mathcal F_s^{(2)}&=(\mathcal F_s^{(1)},C_{20},C_{02}), \\
\mathcal F_s^{(3)}&=(\mathcal F_s^{(2)},C_{30},C_{12}), \\
\mathcal F_s^{(4)}&=(\mathcal F_s^{(3)},C_{40},C_{22},C_{04}).
\end{align}
\ese

\subsection{Construction and selection methods}
\label{subsec:methods}

We combine exact derivative cancellation with two secondary selection criteria: leading-coefficient RMS selection and finite-domain disk-area selection. Exact cancellation fixes the order; the two criteria select among solutions satisfying the same prescribed cancellation conditions.

1) The first method is \textit{exact derivative cancellation}. We impose the target condition $C_0^{(N)}=1/2$ and set every Taylor coefficient through total order $r$ to zero, as in Eq.~\eqref{eq:main-complete-order}. For a given pulse number and phase symmetry, we seek the highest complete order for which these equations admit a solution. The resulting population error begins at total order $q=r+1$ or higher. When the equations have multiple roots or leave continuous phase freedom, derivative cancellation alone does not select a unique sequence.

2) The second method is \textit{RMS residual minimization}. Among solutions of the prescribed exact derivative-cancellation equations,
we calculate the root-mean-square (RMS) magnitude of the Taylor coefficients at
the first nonvanishing order,
\begin{equation}
R_q(\bm\phi)=
\left[
\frac{1}{q+1}\sum_{m=0}^{q}
\left(C_{m,q-m}^{(N)}(\bm\phi)\right)^2
\right]^{1/2}.
\label{eq:rms-objective-main}
\end{equation}
We then select the solution that minimizes $R_q(\bm\phi)$.
This is an RMS over Taylor coefficients in the chosen coordinates, rather than an angular or spatial RMS of the population error. Both this norm and the circular optimization domain depend on the relative scaling of $\varepsilon$ and $\alpha$. This criterion
suppresses the leading local error near
$(\varepsilon,\alpha)=(0,0)$, but it does not directly account for the
geometry of the response at finite errors.

3) The third method is \textit{finite-domain disk-area selection}. Retaining the same prescribed derivative-cancellation conditions, we evaluate $P_N(\varepsilon,\alpha;\bm\phi)$ from the complete, unexpanded SU(2) product over the disk $D_R=\{(\varepsilon,\alpha):\varepsilon^2+\alpha^2\leq R^2\}$ and compute the normalized accepted area
\begin{align}
\mathcal A^{(D)}_{\tau}(\bm\phi)
&=\frac{1}{\pi R^2}\iint_{D_R}d\varepsilon\,d\alpha\nonumber\\
&\quad\times\Theta\!\left(\tau-\left|P_N(\varepsilon,\alpha;\bm\phi)-\tfrac12\right|\right),
\label{eq:disk-area-objective-main}
\end{align}
where $\Theta(x)$ is the Heaviside step function ($\Theta(x)=1$ for $x>0$ and $0$ otherwise). We adopt $R=0.2$ and $\tau=10^{-4}$. The disk assigns equal angular weight in $(\varepsilon,\alpha)$, and $100\mathcal A^{(D)}_{10^{-4}}$ is the percentage of $D_R$ meeting $|P_N-1/2|<10^{-4}$, including disconnected regions.

When the cancellation equations leave continuous phase freedom, the RMS or area objective is optimized on the exact constraint manifold.
When the equations give isolated solutions, all distinct roots found numerically are ranked using the corresponding objective.
Thus the second and third methods refine the first without relaxing its prescribed derivative-cancellation conditions. In both cases the reported sequence is the best candidate found in the numerical search rather than a proven global optimum.

The RMS criterion is local and asymptotic, whereas the disk-area criterion measures finite-domain performance and includes all higher-order terms through the exact propagator.

\section{Universal $\pi/2$ library}
\label{sec:robustness_maps}

The coefficient equations derived in Sec.~\ref{sec:balance_metric} are analytic trigonometric equations for the phases. 
Analytic formulas are available for the lowest pulse numbers considered here, which we derive first. 
For unrestricted sequences with five or more pulses and palindromes with seven or more, the equations have many branches and closed forms are impractical; those phases are obtained as high-precision numerical roots (Sec.~\ref{subsec:numerical-sequences}).
The roots are then selected by the RMS or disk-area criterion defined in Sec.~\ref{subsec:methods}. 
To display finite-error behavior, Figs.~\ref{fig:sym} and~\ref{fig:rms_vs_area} show $\Delta P$ for square pulses versus the normalized detuning $\Delta/\Omega_0$ and Rabi frequency $\Omega/\Omega_0$, with contours at $10^{-1},\ldots,10^{-6}$.

\subsection{Shortest cases: $N=1$, $N=2$, and $N=3$}
\label{subsec:N123}

For a single primitive pulse, Eq.~\eqref{eq:genovU} gives
\begin{equation}
P_1(\varepsilon,\alpha)=\tfrac{1}{2}+\varepsilon,
\label{eq:N1-probability}
\end{equation}
which is independent of $\alpha$. Its error landscape is therefore
horizontal in the universal $(\varepsilon,\alpha)$ plane, while its
population error is linear in $\varepsilon$.

Consider next a two-pulse sequence with
\begin{equation}
\bm{\phi}=(0,\phi_2).
\end{equation}
Direct multiplication of the two propagators in
Eq.~\eqref{eq:Ucp_product} gives
\begin{equation}
P_2(\varepsilon,\alpha)
=
\left(1-4\varepsilon^2\right)
\cos^2\left(\alpha-\frac{\phi_2}{2}\right).
\label{eq:N2-probability}
\end{equation}
The target condition $P_2(0,0)=1/2$ requires
\begin{equation}
\phi_2=\frac{\pi}{2}
\quad\text{or}\quad
\phi_2=\frac{3\pi}{2}
\pmod{2\pi}.
\label{eq:N2-phases}
\end{equation}
The corresponding phase sequences are
\begin{equation}
\bm{\phi}
=
\left(0,\tfrac{1}{2}\right)\pi
\quad\text{or}\quad
\bm{\phi}
=
\left(0,\tfrac{3}{2}\right) \pi.
\end{equation}
Expansion about the ideal point gives
\begin{equation}
P_2-\tfrac{1}{2}
=
\pm\alpha-2\varepsilon^2
\mp4\varepsilon^2\alpha
\mp\tfrac{2}{3}\alpha^3
+\mathcal{O}\left(\alpha^5,\varepsilon^2\alpha^3\right),
\label{eq:N2-expansion}
\end{equation}
where the upper and lower signs correspond, respectively, to the two
choices in Eq.~\eqref{eq:N2-phases}. Hence
\begin{equation}
C_{10}^{(2)}=0,
\quad
C_{01}^{(2)}=\pm1.
\end{equation}
At exact resonance, $\alpha=0$, the two-pulse sequence improves the
population-error dependence from the linear primitive result
$P_1-1/2=\varepsilon$ to the quadratic result
$P_2-1/2=-2\varepsilon^2$. This improvement is obtained at the cost of
introducing linear sensitivity to $\alpha$, whereas the primitive
transition probability is exactly independent of $\alpha$.
Consequently, no target-compatible two-pulse sequence satisfies
complete first-order cancellation.

For three pulses, take
\begin{equation}
\bm{\phi}=(0,\phi_2,\phi_3).
\end{equation}
One solution branch of the target and amplitude-cancellation equations
can be written as
\begin{equation}
\phi_3=\phi_2,
\quad
1+2\cos\phi_2=0.
\label{eq:N3-analytic-phases}
\end{equation}
Thus
\begin{equation}
\phi_2=\phi_3=\pm\frac{2\pi}{3}
\pmod{2\pi},
\end{equation}
or,
\begin{equation}
\bm{\phi}
=
\left(0,\tfrac{2}{3},\tfrac{2}{3}\right)\pi
\quad\text{or}\quad
\bm{\phi} = \left(0,\tfrac{4}{3},\tfrac{4}{3}\right)\pi.
\end{equation}
The two solutions produce mirror-related landscapes. Like the
two-pulse construction, the three-pulse sequence suppresses the
leading amplitude-error contribution but retains directional
dependence on $\alpha$. This branch therefore does not achieve complete first-order cancellation. More generally, if only the target $C_0^{(3)}=1/2$ is imposed and $R_1$ of Eq.~\eqref{eq:rms-objective-main} is minimized over all three-pulse sequences, the minimum is $R_1=1/\sqrt{3}\approx0.58$, at $\phi_2=\phi_3=\arccos(-2/3)$ (the sequence UVH3a of Table~\ref{tab:asymmetric-sequences}). No three-pulse sequence therefore cancels both first-order coefficients, and four pulses are the minimum.

\subsection{Four-pulse one-parameter family}
\label{subsec:N4-family}

The natural exactly parameterized unrestricted sequence for cancelling both universal errors to first order contains four pulses.
Consider the unrestricted phase sequence
\begin{equation}
\bm{\phi}=(0,\phi_2,\phi_3,\phi_4).
\end{equation}
Although there are three variable phases and three nominal conditions,
\begin{equation}
C_0^{(4)}=\frac{1}{2},
\quad
C_{10}^{(4)}=0,
\quad
C_{01}^{(4)}=0,
\label{eq:N4-first-order-conditions}
\end{equation}
these conditions are not independent on the solution branch relevant here.

Set
\begin{equation}
\phi_2=\phi_3=\theta.
\label{eq:N4-equal-middle-phases}
\end{equation}
Direct substitution into the four-pulse propagator gives
\begin{equation}
C_{10}^{(4)}=C_{01}^{(4)}=0
\label{eq:N4-linear-cancellation}
\end{equation}
for arbitrary $\theta$. At the ideal point, the transition probability reduces to
\begin{equation}
P_4(0,0)
=
\sin^2\left(\frac{\phi_4-2\theta}{2}\right).
\label{eq:N4-ideal-probability}
\end{equation}
The target condition $P_4(0,0)=1/2$ therefore requires
\begin{equation}
\phi_4
=
2\theta+\frac{\pi}{2}+k\pi,
\quad
k=0,1,
\label{eq:N4-last-phase}
\end{equation}
where all phases are subsequently reduced modulo $2\pi$. Consequently, the selected four-pulse sequences belong to the one-parameter family
\begin{equation}
\bm{\phi}_4(\theta,k)
=
\left(
0,\theta,\theta,
2\theta+\frac{\pi}{2}+k\pi
\right),
\quad k=0,1.
\label{eq:N4-family}
\end{equation}
Equivalently, on writing $x=\theta/\pi$,
\begin{equation}
\frac{\bm{\phi}_4(x,k)}{\pi}
=
\left(
0,x,x,2x+\tfrac{1}{2}+k
\right)
\pmod 2.
\label{eq:N4-family-pi-2}
\end{equation}

The exact first-order cancellation conditions therefore do not select a unique four-pulse sequence. They leave the continuous parameter $\theta$, together with the two discrete branches distinguished by $k$. The secondary optimization criterion selects a particular member of this family.

Minimization of the leading-order RMS gives
\begin{equation}
\theta_{\mathrm{RMS}}=\frac{5\pi}{4},
\quad k=1,
\end{equation}
and hence
\begin{equation}
\frac{\bm{\phi}_{\mathrm{UVH4a}}}{\pi}
=
\left(0,\frac{5}{4},\frac{5}{4},0\right).
\label{eq:N4-rms-sequence}
\end{equation}
UVH4a is even and palindromic. It therefore has an exactly even probability response in $\alpha$, despite belonging to the unrestricted catalog. The five-pulse first-order count quoted for the symmetric hierarchy refers to odd palindromic sequences.

Selecting the largest accepted area inside the disk gives
\begin{equation}
\frac{\theta_{\mathrm{disk}}}{\pi}
=
1.043739\ldots,
\quad k=0,
\end{equation}
and therefore
\begin{align}
\frac{\bm{\phi}_{\mathrm{UVH4d}}}{\pi}
= (0, 1.043739, 1.043739, 0.587478).
\label{eq:N4-disk-sequence}
\end{align}

Thus UVH4a and UVH4d are the RMS- and disk-area-selected representatives of the same analytic first-order family.
The continuous freedom in Eq.~\eqref{eq:N4-family} also shows that counting the nominal number of equations is not sufficient to determine the dimension of the solution set: on this branch, the Jacobian of the first-order conditions has rank two rather than three.

\subsection{Analytic five-pulse palindromic sequences}
\label{subsec:analytic-five-pulse}

The natural exactly parameterized palindromic sequence for complete first-order compensation contains five pulses. 
We write its phases as
\begin{equation}
\bm{\phi}_5=(0,\phi,\psi,\phi,0).
\label{eq:five-pulse-ansatz}
\end{equation}
By Eq.~\eqref{eq:palindromic-probability}, $C_{01}^{(5)}=0$ identically, so
complete first-order compensation requires only
\begin{equation}
P_5(0,0)=\frac12,
\quad
C_{10}^{(5)}=0.
\label{eq:five-pulse-conditions}
\end{equation}

The system can be solved analytically by introducing the variables
\begin{equation}
u=\tan\frac{\phi}{2},
\quad
v=\tan\frac{\psi}{2}.
\label{eq:five-pulse-tangent-variables}
\end{equation}
On the solution branch containing the RMS-optimal sequence,
Eqs.~\eqref{eq:five-pulse-conditions} become
\begin{subequations}
\label{eq:five-pulse-polynomial-system}
\begin{align}
&2u^3v-u^2v^2+3u^2-2uv+v^2+1=0,
\\
&u^4v^2+u^4+4u^3v-8u^2v^2+8u^2
-20uv+3v^2-5=0.
\end{align}
\end{subequations}
Eliminating $v$ gives
\begin{equation}
(u^2+1)^4
\left(u^6-6u^4-7u^2+16\right)=0.
\label{eq:five-pulse-resultant}
\end{equation}
The factor $u^2+1$ has no real roots. With $z=u^2$, the remaining
equation is the cubic
\begin{equation}
z^3-6z^2-7z+16=0,
\label{eq:five-pulse-cubic}
\end{equation}
while the second tangent variable is
\begin{equation}
v=\frac{u}{4}\left(z^2-4z-9\right).
\label{eq:five-pulse-v}
\end{equation}
Consequently, the phases on this branch are
\begin{subequations}
\label{eq:five-pulse-analytic-phases}
\begin{align}
\phi&=2\arctan\sqrt{z},
\\
\psi&=2\arctan\left[
\frac{\sqrt{z}}{4}\left(z^2-4z-9\right)
\right],
\end{align}
\end{subequations}
where $z$ is a positive root of Eq.~\eqref{eq:five-pulse-cubic}.

The larger positive root can be written as
\begin{align}
z_+
={}&2+2\sqrt{\frac{19}{3}}
\cos\left[
\frac13\arccos\left(
\frac{21\sqrt{3}}{19\sqrt{19}}
\right)
\right]
\nonumber\\
={}&6.688899\ldots .
\label{eq:five-pulse-large-root}
\end{align}
It produces
\begin{equation}
\frac{\bm{\phi}_{5s}}{\pi}
=
(0,
0.765120,
0.891489, 
0.765120, 
0).
\label{eq:UVH5s-analytic}
\end{equation}
The leading probability error is
\begin{equation}
P_5-\frac12
\approx
-\frac12\varepsilon^2
+1.468 \alpha^2
+\mathcal O(3),
\label{eq:UVH5s-leading-error}
\end{equation}
and the corresponding second-order RMS coefficient is
$R_2\approx 0.895$.
This is the smallest value among the analytic five-pulse
palindromic solutions and defines the sequence denoted by UVH5s.

The smaller positive root of Eq.~\eqref{eq:five-pulse-cubic},
\begin{equation}
z_-=1.240059\ldots ,
\end{equation}
gives another inequivalent solution,
\begin{equation}
\frac{\bm{\phi}_{5s}^{(2)}}{\pi}
=
(0, 
0.534178, 
1.179194, 
0.534178, 
0),
\label{eq:UVH5s-second}
\end{equation}
for which
\begin{equation}
P_5-\frac12
=
-\frac12\varepsilon^2
-3.933 \alpha^2
+\mathcal O(3),
\quad
R_2=2.289\ldots .
\end{equation}

The remaining two inequivalent real solutions of
Eqs.~\eqref{eq:five-pulse-conditions} are
\begin{subequations}
\label{eq:five-pulse-other-solutions}
\begin{align}
\frac{\bm{\phi}_{5s}^{(3)}}{\pi}
={}&
(0, 
0.474144, 
0.100780, 
0.474144, 
0),
\\
\frac{\bm{\phi}_{5s}^{(4)}}{\pi}
={}&
(0, 
0, 
0.580431, 
0, 
0).
\end{align}
\end{subequations}
For the first of these,
\begin{equation}
u^2=\frac{4\sqrt{10}-5}{9},
\quad
v=\frac{u}{54}\left(17-9u^2\right),
\end{equation}
whereas the second follows from $u=0$ and $v=\sqrt{5/3}$.
Their second-order RMS values are, respectively,
$R_2=4.343$ and $R_2=4.379$.

Simultaneous phase inversion,
$(\phi,\psi)\longrightarrow
(2\pi-\phi,2\pi-\psi)$,
generates a conjugate partner for each solution. Thus the complete
real solution set modulo $2\pi$ contains eight phase lists, arranged
in four inversion-related pairs. UVH5s, listed in Table~\ref{tab:uvh-expanded}, is the member with the
smallest leading-order RMS.

\begin{figure}[tbph]
\includegraphics[width=1.\linewidth]{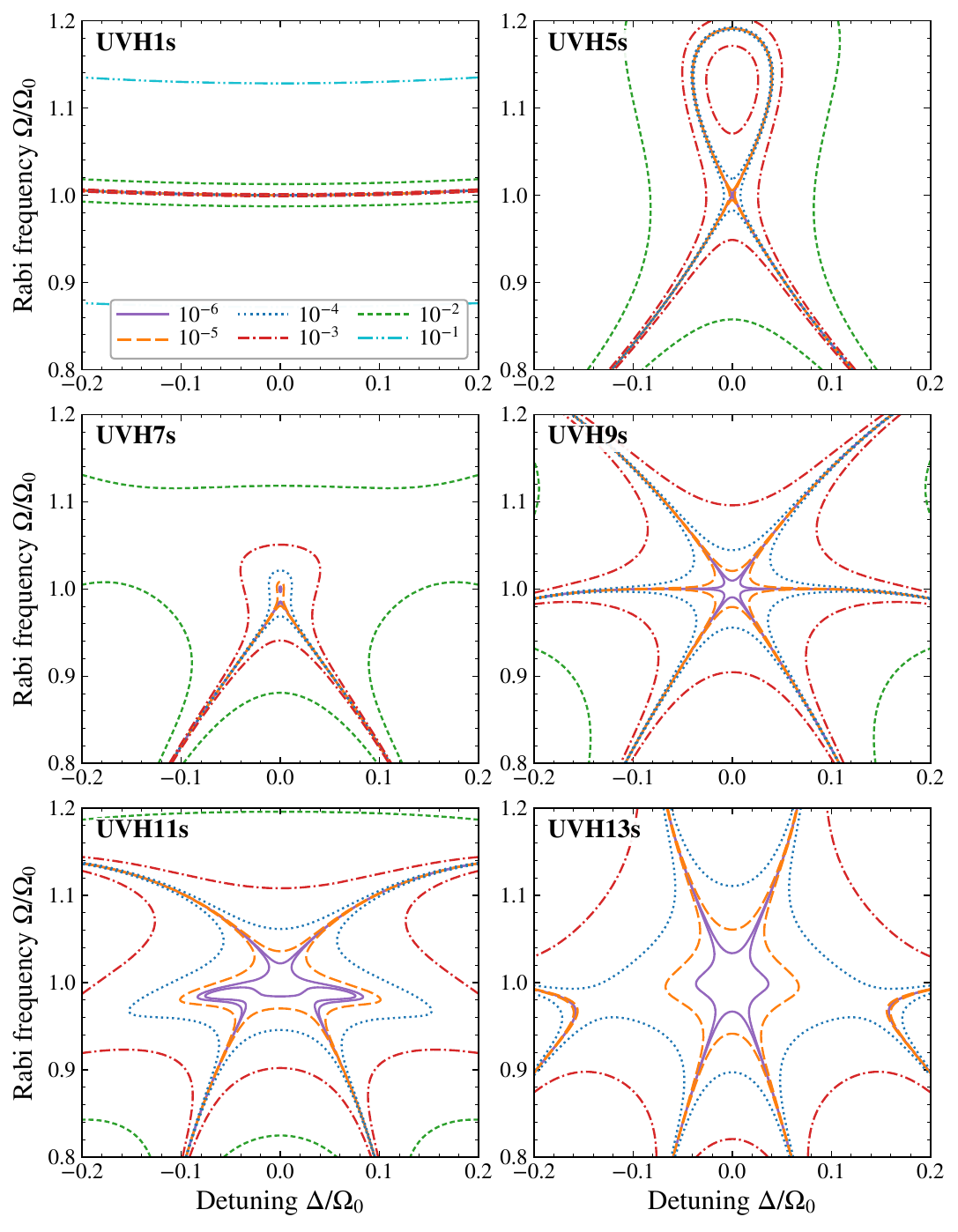}
\caption{Population-balance error $\Delta P$ for a single square $\pi/2$ pulse (UVH1s) and RMS-selected palindromic sequences of square pulses, versus detuning $\Delta/\Omega_0$ and Rabi frequency $\Omega/\Omega_0$, where $\Omega_0$ is the Rabi frequency of the nominal $\pi/2$ pulse. The successive panels show the growth of the low-population-error region as progressively higher cancellation orders are reached. Contours correspond to $\Delta P=10^{-1},10^{-2},\ldots,10^{-6}$.}
\label{fig:sym}
\end{figure}

\subsection{Numerical higher-order sequences}
\label{subsec:numerical-sequences}

For palindromic sequences with $N\geq7$ and unrestricted sequences with
$N\geq5$, we solve Eqs.~\eqref{eq:unrestricted-systems-main}
and~\eqref{eq:palindromic-systems-main} numerically, generating the
coefficients with the recursion of
Eqs.~\eqref{eq:single-pulse-series-main}--\eqref{eq:probability-recursion-main}.
Multiple initial phase sets are used to locate distinct roots, and
symmetry-equivalent roots are removed. Isolated roots are then ranked, and
continuous families are optimized on the constraint manifold, using the RMS
or disk-area objective of Sec.~\ref{subsec:methods}.
Appendix~\ref{app:numerical-verification} reports the verification residuals
and the Sobol evaluation of the disk areas. The full catalogs, with canceled orders, leading residuals and RMS values (and, for the UVH$N$d family, accepted areas), are listed to 15 decimal places in Tables~\ref{tab:uvh-expanded}--\ref{tab:disk-asymmetric} of Appendix~\ref{app:catalogs}.

\begin{figure}[tbph]
\includegraphics[width=1.\linewidth]{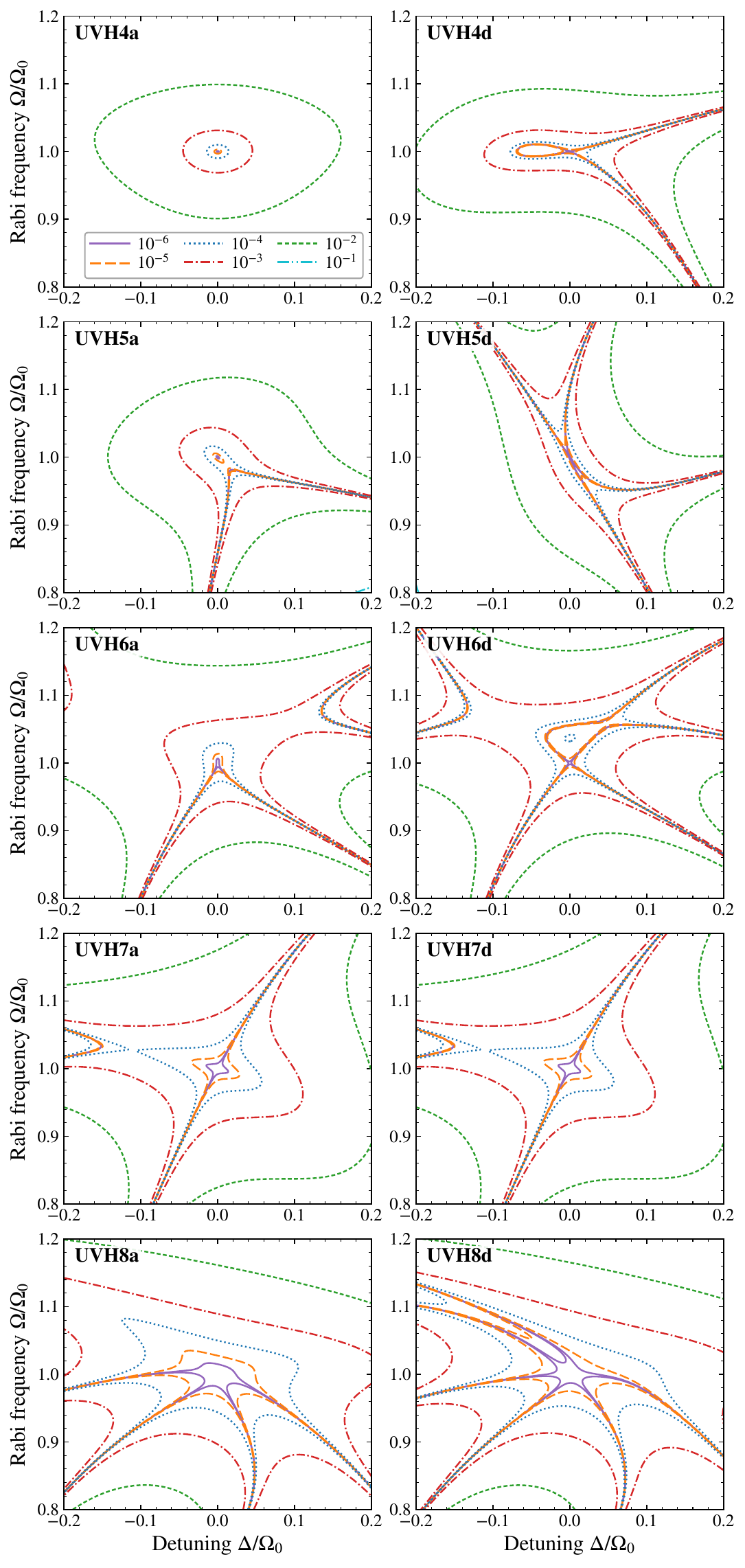}
\caption{Population-balance error $\Delta P$ for RMS-selected (left) and disk-area-selected (right) unrestricted sequences. Square pulses and coordinates as in Fig.~\ref{fig:sym}. In each row, both sequences satisfy the same exact local cancellation conditions; the left-hand sequence is selected by the smallest leading-order RMS found, and the right-hand sequence by the largest accepted area found for $|P_N-1/2|<10^{-4}$ inside the disk $\varepsilon^2+\alpha^2\leq0.2^2$.}
\label{fig:rms_vs_area}
\end{figure}

\section{Robustness landscapes}
\label{sec:robustness-landscapes}

The derivative-cancellation order describes the asymptotic behavior near the
ideal point, but it does not completely determine performance over a finite
error range. The contour plots in this section show the population-balance
error
$\Delta P=\left|P_N-\frac{1}{2}\right|$
for representative symmetric and unrestricted sequences. The contours
correspond to $\Delta P=10^{-1},10^{-2},\ldots,10^{-6}$. The physical-coordinate two-level landscapes use the
standard rotating-wave model (with $\hbar=1$),
$
H_j=\frac{1}{2}
\left[
\Omega\cos\phi_j\,\sigma_x
-\Omega\sin\phi_j\,\sigma_y
+\Delta\,\sigma_z
\right]$, where $\Omega$ is the Rabi frequency, $\Delta$ is the detuning, and
$\phi_j$ denotes the phase of the $j$th pulse. For rectangular pulses $\Omega$ is constant; for the DRAG models below the time-dependent in-phase and quadrature envelopes replace the transverse terms.

\subsection{Symmetric sequences of increasing order}

Figure~\ref{fig:sym} compares RMS-selected symmetric sequences with increasing
pulse number. Palindromicity makes the transition probability exactly even in
the phase-error parameter,
$P_N(\varepsilon,-\alpha)=P_N(\varepsilon,\alpha)$,
and therefore produces error landscapes symmetric with respect to the sign of
the detuning-induced phase error.

The figure includes both members of the natural complete-order hierarchy and
intermediate-length sequences. UVH5s and UVH7s cancel the complete first-order
response, while the additional phases of UVH7s are used to reduce the
second-order residual. Similarly, UVH9s and UVH11s cancel all terms through
second order, with UVH11s using its additional freedom to suppress the leading
third-order contribution. UVH13s is the first member shown that cancels all
terms through third order.

The contours demonstrate the progressive flattening of the response around
the ideal point. Raising the complete cancellation order suppresses the asymptotic error to a higher power, while adding pulses at fixed order can
also produce a substantial improvement by reducing the leading residual
coefficients. Consequently, robustness does not depend on the formal order
alone: the magnitude and anisotropy of the first nonvanishing terms also
determine the visible contour geometry.

\subsection{RMS versus disk-area selection}

Figure~\ref{fig:rms_vs_area} compares the RMS-selected ($\mathrm{UVH}N\mathrm{a}$, left) and disk-area-selected ($\mathrm{UVH}N\mathrm{d}$, right) sequences at equal pulse counts $N=4\text{--}8$, where both columns satisfy the same local cancellation order. Because no palindromic constraint is imposed, the landscapes are generally asymmetric in detuning $\Delta/\Omega_0$, with the even-palindromic $\mathrm{UVH4a}$ as an exception.

The comparison illustrates the trade-off between local and finite-domain selection: $\mathrm{UVH}N\mathrm{a}$ suppresses the leading error near $(\Delta/\Omega_0,\Omega/\Omega_0)=(0,1)$, whereas $\mathrm{UVH}N\mathrm{d}$ reshapes higher-order contours to enlarge the $|P_N-1/2|<10^{-4}$ region inside the reference disk $\varepsilon^2+\alpha^2\leq 0.2^2$ (at $N=7$, both criteria select the same second-order solution). Adding pulses does not guarantee a monotonic increase in the accepted area (Table~\ref{tab:disk-asymmetric}), since finite-domain behavior depends on higher-order residuals, the imposed constraints, and the chosen specification $(R,\tau)$. The RMS and disk-area families should therefore be regarded as complementary: the former is preferable when the errors are known to remain very close to the nominal operating point, whereas the latter is preferable when robustness is required over a specified finite range.

Because Fig.~\ref{fig:rms_vs_area} is plotted in physical square-pulse coordinates rather than universal coordinates $(\varepsilon,\alpha)$, the nonlinear primitive map distorts both areas and directions; the universal disk area of Eq.~\eqref{eq:disk-area-objective-main} therefore cannot be read directly from these physical-plane contours.

\subsection{Application to DRAG-shaped pulses}
\label{subsec:drag}

\begin{figure}[t]
\includegraphics[width=1.\columnwidth]{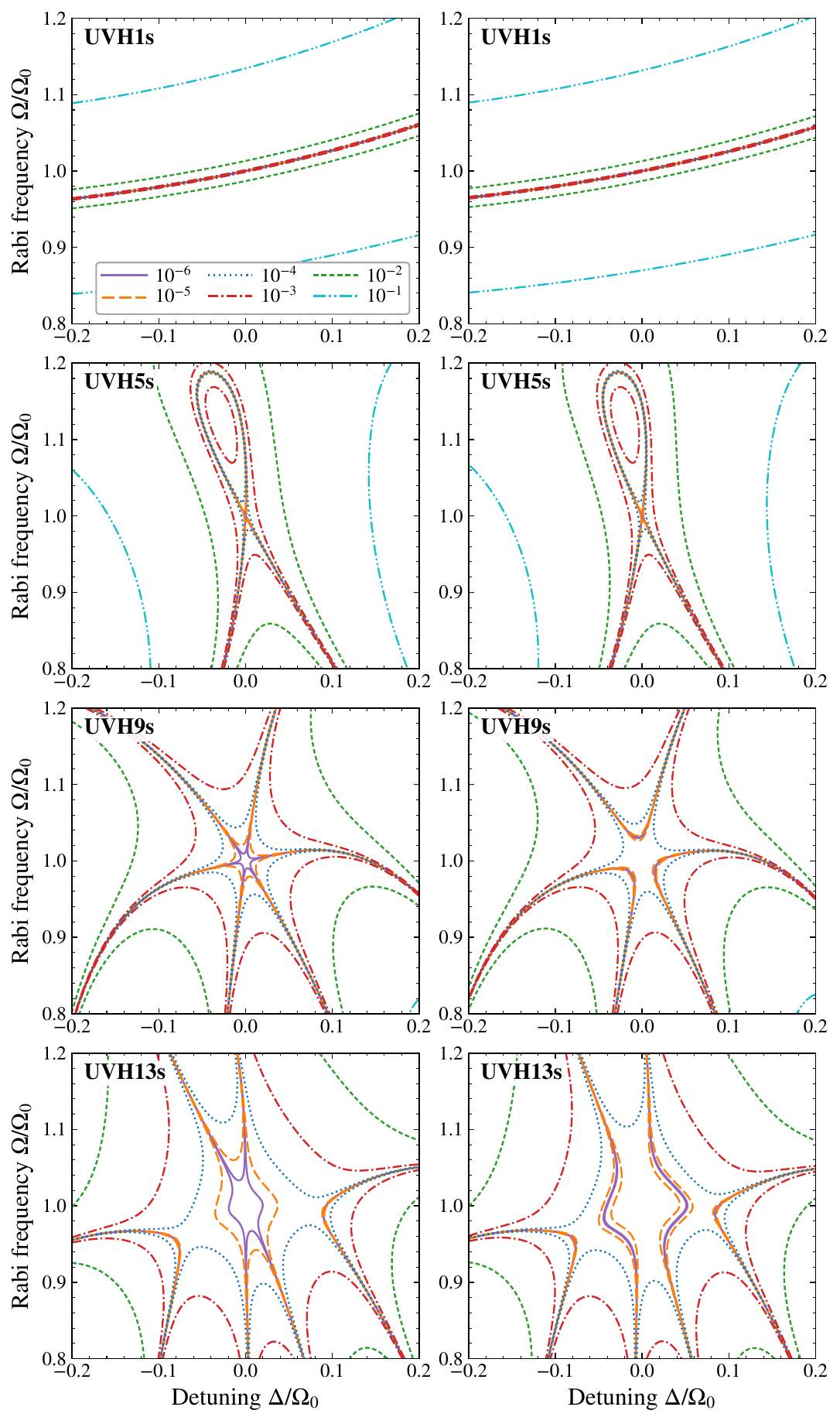}
\caption{Population-balance error $\Delta P = \vert{}P_N - 1/2\vert{}$ for DRAG-shaped nominal $\pi/2$ pulses. The left column shows the two-level model and the right column shows the five-level transmon model, which includes the higher transmon levels and their leakage couplings. From top to bottom, the rows correspond to a single primitive pulse (UVH1s), UVH5s, UVH9s, and UVH13s. The axes represent normalized detuning $\Delta/\Omega_0$ and Rabi frequency $\Omega/\Omega_0$, with contour lines indicating $\Delta P = 10^{-1}, 10^{-2}, \ldots, 10^{-6}$. The pulse duration is fixed at $T = 16\,\mathrm{ns}$ with an in-phase envelope $\Omega_I(t) = \Omega\sin^2(\pi t/T)$ for $0 \leq t \leq T$. The five-level anharmonicity is $-2\pi \times 250\,\mathrm{MHz}$. The nominal peak Rabi frequency is defined as $\Omega_0 = \kappa\pi/T$, where $\kappa$ is the amplitude multiplier.
For the two models, $\kappa$ and the carrier offset $\omega_{\mathrm{d,cal}} - \omega_{01}$ are jointly calibrated to produce the minimal error for UVH1s. This calibration is shared by all sequences within that model. The quadrature envelope is $\Omega_Q=\beta\,d\Omega_I/dt$ with $\beta=-1.07$~ns. The calibrated values are $\kappa=0.9954$ and $(\omega_{\mathrm{d,cal}}-\omega_{01})/2\pi=-1.92$~MHz for the five-level model, and $\kappa=0.9960$ and $-2.76$~MHz for the two-level model.}
\label{fig:drag-comparison}
\end{figure}

To connect the universal error coordinates with a control model
used for superconducting qubits, we simulate the same palindromic sequences
using DRAG-shaped nominal $\pi/2$ primitives. We consider both a two-level
model and a five-level transmon model, the latter explicitly including higher excited states and their leakage coupling. Previous work on CPs in multilevel systems has already  shown that systematic errors can be cancelled while leakage dynamics are treated explicitly \cite{Shi2021,tonchev2025}.

Figure~\ref{fig:drag-comparison} shows the population-balance
error as a function of normalized detuning and Rabi frequency. The left and
right columns correspond to the two-level and five-level DRAG models,
respectively, while the rows show the primitive pulse and UVH5s, UVH9s, and
UVH13s. Increasing the cancellation order progressively enlarges and flattens
the low-error region. The close agreement between the two columns shows that the population robustness generated by the composite phases is largely retained in the five-level model for the parameters used in this simulation.

These are not sequences reoptimized for the DRAG Hamiltonian:
the universal CPs are used without modification. The comparison is
therefore a model-specific test of their transfer to a realistic pulse shape,
not an extension of the SU(2) framework to arbitrary leakage dynamics. In the five-level model, $P_N$ denotes the unconditional population of $\ket{1}$, so proximity to $1/2$ alone does not determine the population remaining in $\ket{0}$ or the leakage. The plotted quantity tests only the population target; along all experimental sweeps of Sec.~\ref{sec: experiment}, the leakage out of the qubit subspace in this model stays below $1.1\times10^{-4}$ (Appendix~\ref{app:model-hardware}).

\section{Hardware validation on superconducting qubits}
\label{sec: experiment}

\begin{figure*}[htbp]
    \centering
    \includegraphics[width=0.88\textwidth]{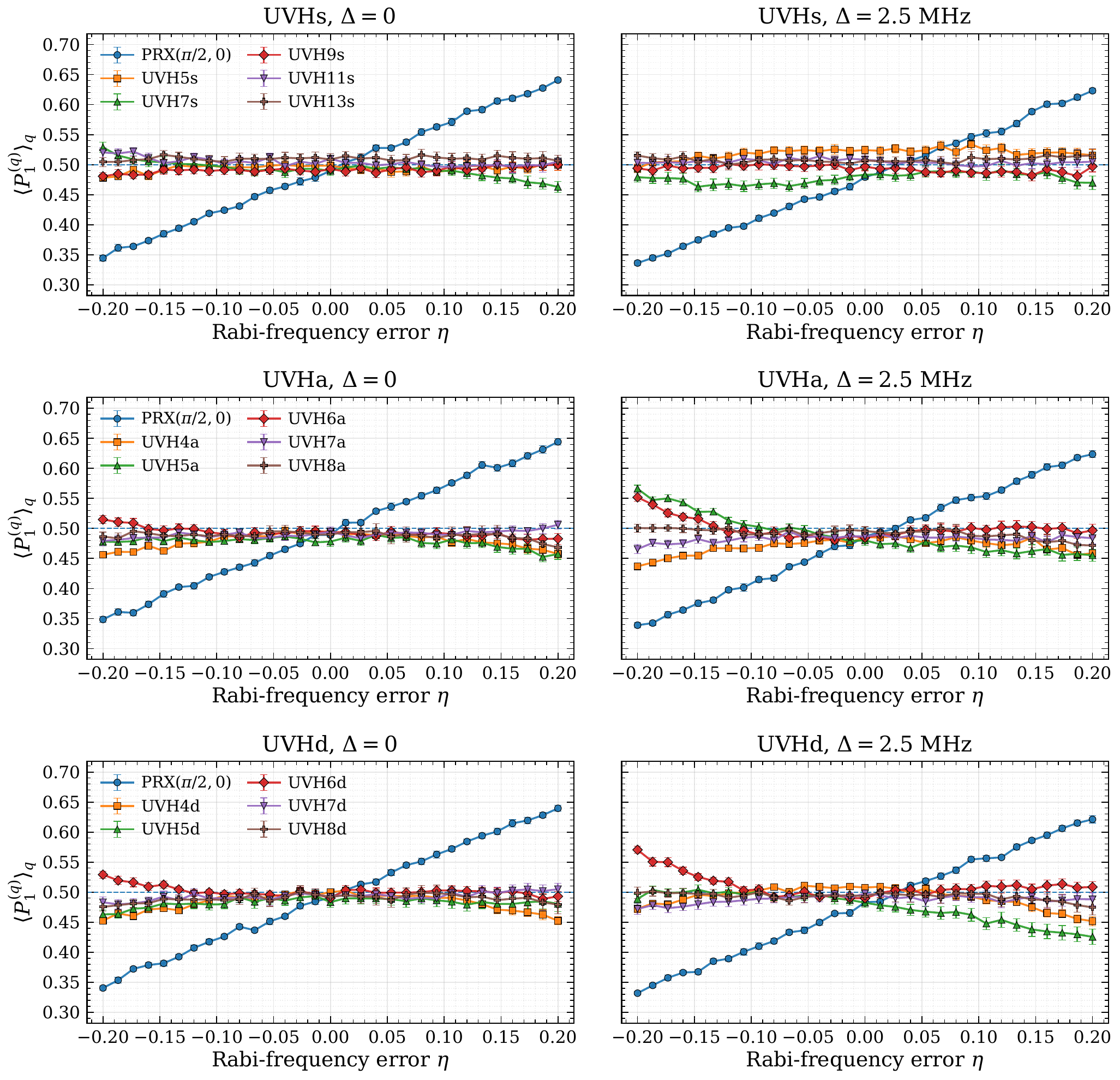}
    \caption{Averaged population $\langle P_{1}^{(q)}\rangle_{q}$ of state $\ket{1}$ measured on all 20 qubits of IQM Garnet with 1024 shots per qubit, during a Rabi-frequency error $\eta$ sweep. Rows correspond to the composite pulse (CP) families UVHs (top), UVHa (middle), and UVHd (bottom). The left column represents the baseline performance with no detuning error ($\Delta = 0$ MHz). The right column demonstrates the population-transfer robustness under a constant detuning error of $\Delta = 2.5$ MHz. Error bars show the standard error of the mean across the qubit ensemble. No readout error mitigation is applied. Model curves are compared with these data in Appendix~\ref{app:model-hardware}.}
    \label{fig:rabi-experiment}
\end{figure*}

\begin{figure*}[htbp]
    \centering
    \includegraphics[width=0.88\textwidth]{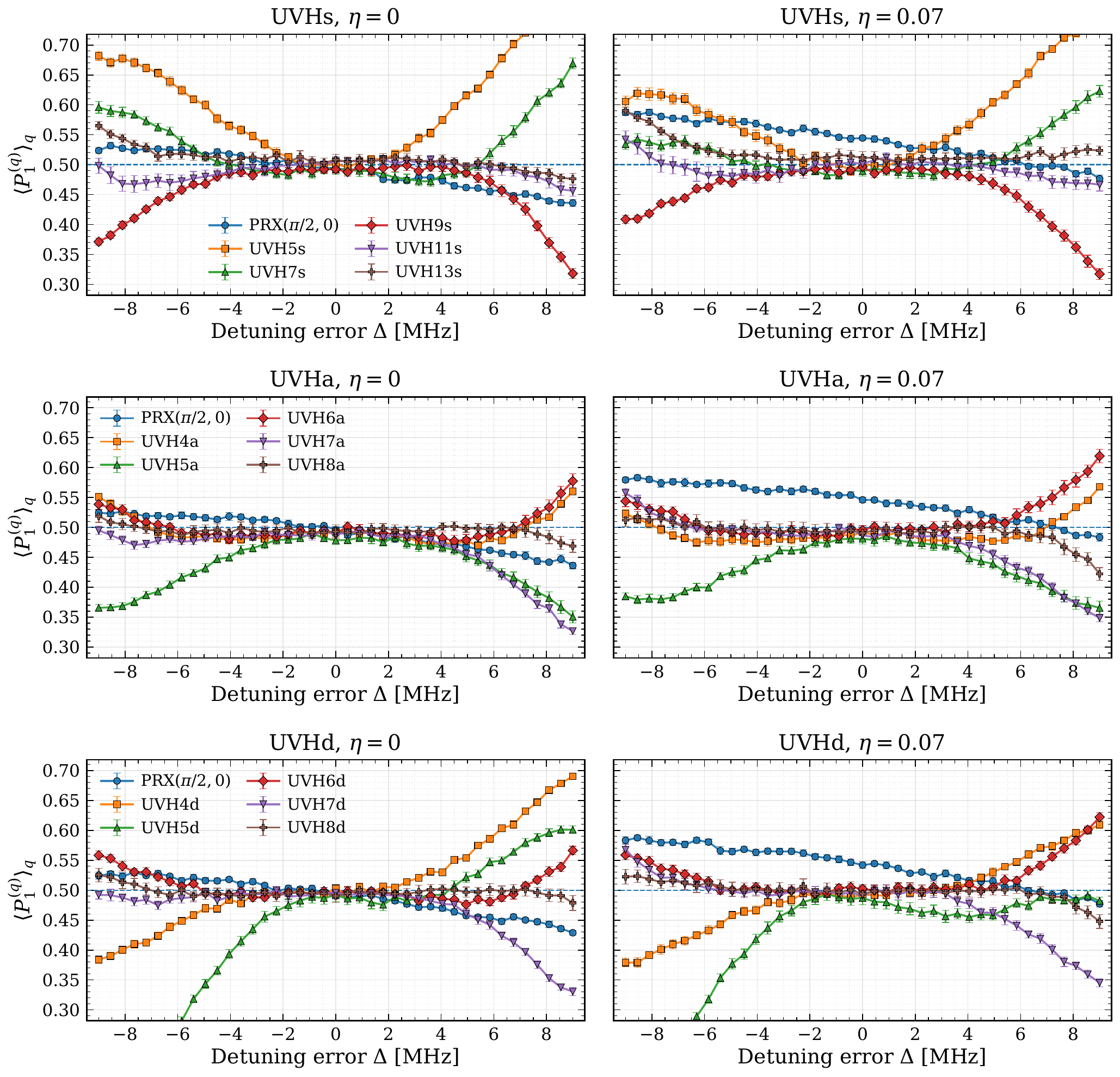}
    \caption{Averaged population $\langle P_{1}^{(q)}\rangle_{q}$ of state $\ket{1}$ measured on all 20 qubits of IQM Garnet with 1024 shots per qubit, during a detuning error $\Delta$ sweep. Rows correspond to the composite pulse (CP) families UVHs (top), UVHa (middle), and UVHd (bottom). The left column represents the baseline performance with no Rabi-frequency error ($\eta = 0$). The right column demonstrates the population-transfer robustness under a constant Rabi-frequency error of $\eta = 0.07$. Error bars show the standard error of the mean across the qubit ensemble. No readout error mitigation is applied. Model curves are compared with these data in Appendix~\ref{app:model-hardware}.}
    \label{fig:DetuningIQM}
\end{figure*}

We experimentally test representative UVH$N$ sequences on IQM Garnet, a 20-transmon superconducting processor \cite{Abdurakhimov2024,Koch07}, extending earlier demonstrations of composite-pulse error compensation on cloud-based superconducting quantum processors \cite{TorosovIBM2022}. The universal coordinates $(\varepsilon,\alpha)$ are not identical to laboratory amplitude and frequency errors; the experiment instead asks whether the same phase sequences remain effective when the primitive pulse is subjected to realistic superconducting-qubit control errors. The hardware also departs slightly from the assumptions of Sec.~\ref{subsec:su2-model}: because all qubits are driven simultaneously, microwave crosstalk and residual $ZZ$ coupling can make a qubit's primitive depend on its neighbors, contrary to (i), and leakage and imperfect initialization affect (iii). The measurements below show that the compensation survives these imperfections.

Native single-qubit control on IQM Garnet combines calibrated $\pi/2$ pulses with virtual-$Z$ frame updates~\cite{McKay2017}. Each pulse lasts $T=16$~ns (32 samples at 2~GSa/s) and has a sine-squared in-phase envelope with a DRAG derivative quadrature~\cite{Motzoi2009,Gambetta2011}. Its peak Rabi frequency is $\Omega_0/2\pi\approx31$~MHz (Sec.~\ref{subsec:drag}), so the $2.5$~MHz detuning and the $\pm9$~MHz sweep range used below correspond to $\Delta/\Omega_0\approx0.08$ and $0.29$. We use the native gate $\mathrm{PRX}(\pi/2,\phi)$ as the primitive; it applies the phase $\phi$ in the same sense as Eq.~\eqref{eq:genovU}, so the tabulated phase lists are used as written.

Amplitude errors are introduced by scaling the calibrated pulse amplitude by $1+\eta$, and detuning errors by shifting the drive frequency from its calibrated value by $\Delta$ (quoted in MHz as $\Delta/2\pi$).

For each experiment, the pulse sequence is applied simultaneously to all qubits of the processor and the resulting state is measured over $N_{\mathrm{shots}}=1024$ shots. For each qubit $q$, the population of the $\ket{1}$ state is estimated as $P_1^{(q)}=N_1^{(q)}/N_{\mathrm{shots}}$, where $N_1^{(q)}$ is the number of shots in which qubit $q$ is measured in $\ket{1}$. The reported population is then obtained by averaging over the $N_q$ measured qubits,
$\left\langle P_1^{(q)}\right\rangle_q = N_q^{-1}\sum_{q=1}^{N_q}P_1^{(q)}$.
The uncertainty is quantified by the standard error of the mean across the qubit ensemble, $\mathrm{SEM}=s_{P_1}/\sqrt{N_q}$, where $s_{P_1}$ is the sample standard deviation. Averaging over the $N_q=20$ qubits keeps the sign of $P_1-1/2$, so the data can be compared directly with theory, and lowers the binomial contribution to the uncertainty from $\approx0.016$ to $\approx0.0035$. The plotted SEM is somewhat larger, since it also captures the variation between non-identical qubits. Individual qubits deviate from the average by qubit-dependent offsets: at the nominal point, the per-qubit populations span 0.44--0.54 for the native pulse and 0.32--0.63 for the composite sequences, or 0.42--0.56 without QB7 and QB12, two of the three qubits with the largest PRX error in the calibration data. The per-qubit data and calibration snapshots are available in Ref.~\cite{github_repo}.

The first experiment scans the Rabi-frequency error over $\eta\in[-0.2,0.2]$, on resonance and at a detuning of $\Delta/2\pi=2.5$~MHz (Fig.~\ref{fig:rabi-experiment}, left and right columns). On resonance, the native pulse responds linearly, $\langle P_1^{(q)}\rangle_q-1/2\approx\pi\eta/4$ [Eq.~\eqref{eq:amplitude-map-proof}], and deviates from $1/2$ by up to 0.08 at $|\eta|=0.1$ and 0.16 at $|\eta|=0.2$. The composite sequences flatten this response: almost all stay within 0.02 of $1/2$ for $|\eta|\le0.1$, and those with $N\ge8$ within about 0.03 over the whole sweep. The largest deviations at $|\eta|=0.2$, up to 0.05, occur for UVH4a, UVH4d, UVH5a, UVH5d, and UVH7s, in line with the model, which predicts 0.03--0.05 (Appendix~\ref{app:model-hardware}).

When a detuning error is introduced, a wider variation in sequence performance emerges. The behavior of the native implementation remains similar to the resonance case, although the point at which it reaches half-population transfer is shifted. For the three pulse families, however, a clear divide is visible between shorter and longer pulses. The shorter sequences typically exhibit a non-zero error at $\eta = 0$, alongside a reasonably flat profile away from the ideal point. In contrast, the longer pulses' performance is identical to, or in some cases slightly better than, that of the $\Delta=0$ case, staying close to the ideal $\langle P_{1}^{(q)}\rangle_{q}= 0.5$ for $\eta \in [-0.15, 0.15]$. This demonstrates that CP sequences must be carefully chosen prior to application based on expected error ranges, as longer pulses may be required to compensate for significant drifts away from $\Delta = 0$.

The second set of experiments evaluates the performance of the UVH$N$ sequences against detuning errors in the interval $\Delta \in [-9,9]$ MHz (Fig.~\ref{fig:DetuningIQM}). In the left column, we isolate the detuning error by varying $\Delta$ and maintaining $\eta=0$. In this regime, the native primitive remains close to $0.5$ near $\Delta = 0$, showing only a small linear tilt ($\approx -0.0055\,\mathrm{MHz}^{-1}$). Unlike a purely real drive, whose population response is even in detuning (Appendix~\ref{appendix:map}), the DRAG quadrature component breaks this symmetry and produces a slope. Because the native pulse is already relatively insensitive near resonance, shorter composite sequences such as UVH5d and UVH5s underperform it, whereas longer sequences such as UVH8a and UVH8d maintain near-ideal population transfer across almost the entire detuning interval. 

The advantage of UVH$N$ CP becomes more visible when a simultaneous amplitude error of $\eta = 0.07$ is introduced. In this case, the primitive pulse shifts significantly away from the target half-population transfer even at resonance ($\Delta=0$). While again most of the shorter CPs fail to adequately compensate for the presence of both errors, the longer sequences, notably UVH11s, UVH8a, UVH8d, UVH6a and UVH6d, demonstrate an essentially flat error profile for $\Delta \in [-4, 4]$ MHz. These results favor appropriately selected longer sequences when both error channels are present over the ranges tested here.

Using only the nominal pulse and transmon parameters of Sec.~\ref{subsec:drag}, with no fitted parameters, the five-level DRAG model reproduces all 72 measured curves of Figs.~\ref{fig:rabi-experiment} and~\ref{fig:DetuningIQM}, including the detuning slope of the native pulse, with RMS deviations of 0.003--0.015 (Appendix~\ref{app:model-hardware}). The plateaus at $P_1\approx1/2$ are therefore not a sign of decoherence toward a mixed state, as expected for sequences of 64--208~ns, more than an order of magnitude less than the coherence times on the measurement days~\cite{github_repo}. The main differences between data and model are constant offsets of the measured plateaus, up to 0.02, well above the shot noise of the averaged data ($\approx0.0035$). A substantial part of them comes from individual poorly performing qubits: in Fig.~\ref{fig:rabi-experiment}, for example, the offset of $+0.010$ for UVH13s falls to $+0.004$ without QB7, one of the two qubits with the largest PRX error.

Overall, the measurements experimentally validate the performance of the UVH$N$ CPs in mitigating both isolated and simultaneous control errors on a superconducting processor. While native DRAG implementations and shorter composite sequences struggle against simultaneous amplitude and frequency offsets, the longer UVH$N$ sequences successfully maintain near-ideal population transfer across a broad error landscape. 

\section{Conclusion}
\label{sec: conclusion}

We have extended universal composite-pulse design to equal-population transfer with identical nominal $\pi/2$ primitives. Unlike for population inversion, the sequences must compensate for variations in the diagonal phase $\alpha$ together with the transition-probability error $\varepsilon$, so complete cancellation is defined at the probability level by suppressing every bivariate coefficient of total degree up to $r$. This produces the unrestricted hierarchy UVH4a, UVH7a, UVH11a, UVH16a, and UVH22a ($r=1,\ldots,5$) and the palindromic hierarchy UVH5s, UVH9s, UVH13s, and UVH19s ($r=1,\ldots,4$). The shorter unrestricted sequences trade exact $\alpha$ symmetry for a lower pulse count; palindromic sequences use more primitives but have error landscapes that are exactly even in $\alpha$.

Because the same formal cancellation order can yield different finite-error behavior, we compared two secondary selection criteria: the smallest leading-order RMS (UVH$N$a) and the largest area with $|P_N-1/2|<10^{-4}$ inside the disk $\varepsilon^2+\alpha^2\leq 0.2^2$ (UVH$N$d). This illustrates how finite-domain selection complements local cancellation order without relaxing the exact local constraints.

The IQM Garnet measurements show that representative UVH$N$ sequences suppress systematic Rabi-frequency errors and retain broad low-error responses when amplitude and detuning errors coexist. They demonstrate the practical use of both unrestricted and palindromic sequences; matched-order comparisons provide a direct way to assess the pulse-count advantage under the same hardware conditions. A five-level model without fitted parameters reproduces all measured curves (Appendix~\ref{app:model-hardware}).

Because the design constrains only the transition probability, these sequences apply directly wherever the relative phase is irrelevant, as in $Z$-basis equal-weight sampling~\cite{HerreroCollantes2017}, readout calibration, and ensemble population splitting~\cite{Levitt86,Dunning2014}. The same construction can also be extended to other target populations and primitive areas. Adding the output phase as a further condition is the natural next step toward universal fixed-axis $\pi/2$ gates for interferometry and quantum logic~\cite{Cummins2003,Gevorgyan2021,tonchev2025}.

\acknowledgments
This research is supported by the Bulgarian national plan for recovery and resilience, contract BG-RRP-2.004-0008-C01 (SUMMIT: Sofia University Marking Momentum for Innovation and Technological Transfer), project number 3.1.4, by the QuantERA project FALCON and by the Student Council of Sofia University  ``St. Kliment Ohridski''.

\section*{AI Use Disclosure}
We used Claude Opus 5.5 (Anthropic) to revise the text, assist with analyzing the hardware data, and write the code for the comparison in Appendix~\ref{app:model-hardware}. We used Gemini 4 Neon (Google) to review and polish the repository code. All AI assistance was conducted under our direction and independently verified by us. We take full responsibility for the content.

\appendix

\section{Numerical construction and verification}
\label{app:numerical-verification}

\subsection{Derivative-selected sequences}

To evaluate the recursion in Eqs.~\eqref{eq:single-pulse-series-main}--\eqref{eq:probability-recursion-main}, we expand the primitive matrix elements as
\begin{align}
\sqrt{\frac12\pm\eps}
&=
\frac{1}{\sqrt2}
\left(
1\pm\eps-\frac{\eps^2}{2}\pm\frac{\eps^3}{2}
-\frac{5\eps^4}{8}\pm\frac{7\eps^5}{8}+\cdots
\right),
\\
e^{\pm\ii\al}
&=
1\pm\ii\al-\frac{\al^2}{2}
\mp\frac{\ii\al^3}{6}
+\frac{\al^4}{24}
\pm\frac{\ii\al^5}{120}+\cdots,
\end{align}
and truncate every intermediate matrix product to total degree $r_{\max}$ before forming $P_N=\left|(U_{\CP})_{21}\right|^2$. The phase sequences are then obtained by solving Eqs.~\eqref{eq:unrestricted-systems-main} and \eqref{eq:palindromic-systems-main} numerically with the probability coefficients as residuals $\rho_j$. For the fourth-order solutions, the unrounded roots satisfy all cancellation conditions to
\begin{subequations}
\begin{align}
\max_j |\rho_j(\mathrm{UVH16a})|&=2.4\times10^{-13},\\
\max_j |\rho_j(\mathrm{UVH19s})|&=2.6\times10^{-13},
\end{align}
\end{subequations}
with similar accuracy at the other orders. With the 15-decimal phases listed in Tables~\ref{tab:uvh-expanded}--\ref{tab:disk-asymmetric}, all 38 tabulated sequences satisfy their cancellation conditions to $8\times10^{-11}$.

\subsection{Disk-area-selected sequences}
\label{app:disk-method}

The UVH$N$d sequences satisfy the same exact derivative-cancellation conditions as UVH$N$a ($r=1$ for $N=4\text{--}6$, $r=2$ for $N=7\text{--}10$, and $r=3$ for $N=11\text{--}13$). In contrast to purely finite-domain numerical optimizations~\cite{Wu2023,Shi2024}, these local constraints are kept exact throughout. For each phase vector on this constraint set, we compute $P_N(\varepsilon,\alpha;\bm\phi)$ from the full matrix product in Eq.~\eqref{eq:Ucp_product} and evaluate the disk area in Eq.~\eqref{eq:disk-area-objective-main} at $R=0.2$ and $\tau=10^{-4}$, counting all points in the disk that meet $|P_N-1/2|<\tau$ (including disconnected regions). Isolated roots are ranked by this area, and any remaining continuous phase freedom is varied on the constraint manifold to increase it.

After selection, every UVH$N$d phase list is checked against its cancellation equations at full precision, and the areas in Table~\ref{tab:disk-asymmetric} are computed with $2^{20}$
scrambled Sobol points~\cite{Sobol1967,Owen1998} mapped uniformly onto the disk; a second scramble and a $2^{18}$-point sample change them by less than $0.01$ percentage points~\cite{github_repo}. Because the numerical search samples a finite number of starting points for a single choice of $(R,\tau)$, the listed sequences are the best solutions found rather than proven global optima, and their ranking relative to UVH$N$a can change if $R$ or $\tau$ is varied.

\section{Local map from physical errors to universal parameters}
\label{appendix:map}

Consider a real pulse in the rotating-wave approximation,
\begin{equation}
H(t;\eta,\delta)=\frac{\hbar}{2}
\left[(1+\eta)\Omega(t)\sigma_x+\delta\sigma_z\right],
\label{eq:physical-error-H}
\end{equation}
where $\eta$ is a fractional Rabi-frequency error, $\delta$ is a static
detuning, and $\int_0^T\Omega(t)dt=\pi/2$. This model is used only to derive
the local relation between physical errors and the universal propagator
coordinates; the composite phases themselves do not depend on it.

At $\delta=0$, Hamiltonians at different times commute and
\begin{equation}
P(\eta,0)=\sin^2\!\left[\frac{(1+\eta)\pi}{4}\right]
=\frac12+\frac{\pi}{4}\eta-\frac{\pi^3}{96}\eta^3+O(\eta^5).
\label{eq:amplitude-map-proof}
\end{equation}
Thus the probability error is linear in fractional amplitude error at a
nominal $\pi/2$ pulse; the quadratic amplitude term vanishes for uniform
amplitude scaling.

For a real drive,
\begin{equation}
H(t;\eta,-\delta)=\sigma_xH(t;\eta,\delta)\sigma_x.
\end{equation}
The propagator has the same transformation property. Since the two
off-diagonal elements of an SU(2) propagator have equal modulus,
\begin{equation}
P(\eta,-\delta)=P(\eta,\delta).
\label{eq:detuning-even-proof}
\end{equation}
The probability therefore contains no odd power of static detuning, and near
the ideal point
\begin{equation}
\varepsilon=P-\frac12
=\frac{\pi}{4}\eta+b_{02}\delta^2
+b_{12}\eta\delta^2+O(\eta^3,\eta^2\delta^2,\delta^4),
\label{eq:epsilon-physical-expansion}
\end{equation}
where the detuning coefficients depend on the pulse envelope.

To obtain the phase response, define
\bse
\begin{align}
\theta(t)&=\int_0^t\Omega(t')dt',\\
I_c&=\int_0^T\cos\theta(t)dt,\\
I_s&=\int_0^T\sin\theta(t)dt.
\end{align}
\ese
First-order interaction-picture perturbation theory yields
\begin{equation}
\alpha = -\frac{\delta}{2}(I_c+I_s) + O(\eta\delta,\delta^3).
\label{eq:alpha-static-proof}
\end{equation}
Hence $\alpha$ is linear in static detuning, with a pulse-shape-dependent
coefficient. At exact resonance the diagonal Cayley-Klein parameter is real
for every amplitude scaling, so pure amplitude error cannot generate
$\alpha$; amplitude dependence begins through mixed terms such as
$\eta\delta$.

For a weak time-dependent detuning or chirp $\delta(t)=\chi f(t)$, the same
calculation yields
\begin{align}
\alpha=-\frac{\chi}{2}\bigg[
&\int_0^T f(t)\cos\theta(t)dt
+\int_0^T f(t)\sin\theta(t)dt\bigg]
+O(\chi^2).
\label{eq:alpha-chirp-proof}
\end{align}
A chirp therefore produces a linear phase response in general. Its linear
term vanishes only when the bracketed pulse-shape functional is zero; a
quadratic or higher-order onset requires an additional symmetry or design
condition.

\section{Five-level model versus hardware data}
\label{app:model-hardware}

Here we compare the five-level DRAG model of Sec.~\ref{subsec:drag} with the
hardware data of Figs.~\ref{fig:rabi-experiment} and~\ref{fig:DetuningIQM}. The
model uses the parameters given in the caption of Fig.~\ref{fig:drag-comparison}
and the tabulated phase lists; nothing is fitted to the data. The programmed
detuning $\Delta$ is added to the calibrated carrier offset, and the drive
amplitude is scaled by $1+\eta$.

\begin{figure*}[t]
\includegraphics[width=\textwidth]{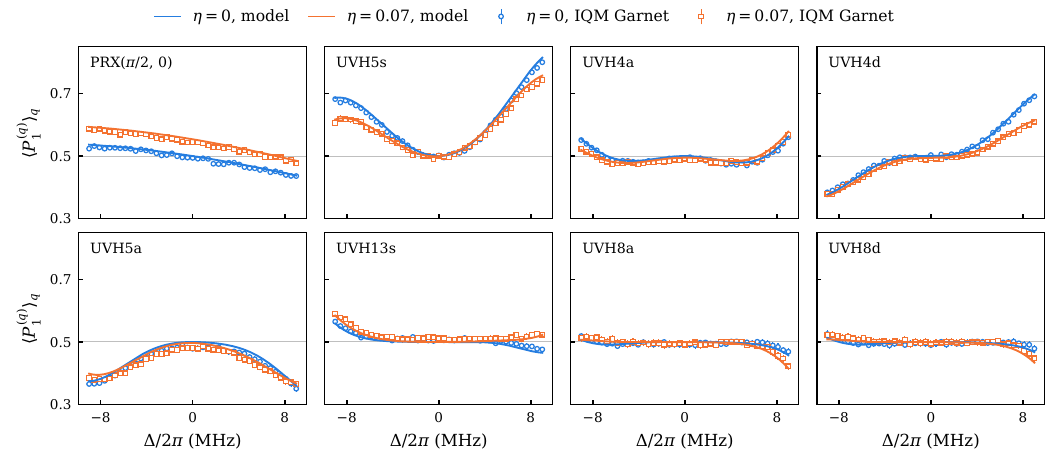}
\caption{Detuning sweeps of Fig.~\ref{fig:DetuningIQM} (symbols) compared with
the five-level DRAG model of Sec.~\ref{subsec:drag} (lines), which has no fitted
parameters. Shown are the native pulse PRX($\pi/2$, 0) (UVHs run), the curve
with the largest model deviation (UVH5a), and the shortest (top) and longest
(bottom) sequence of each family. Blue circles, $\eta=0$; orange squares,
$\eta=0.07$. Error bars show the standard error of the mean over 20 qubits; no
readout correction is applied. The gray line marks $P_1=1/2$.}
\label{fig:model-hardware}
\end{figure*}

Over all 72 measured curves, the RMS deviation between the qubit-averaged
population and the model is 0.003--0.015, with a median of 0.008
(Table~\ref{tab:model-hardware}); the largest deviation at a single point is
0.030. The mean signed deviation of each curve lies between $-0.014$ and
$+0.010$, consistent with the qubit-to-qubit calibration offsets discussed in Sec.~\ref{sec: experiment} and with readout asymmetry. Along all sweeps the model leakage
stays below $1.1\times10^{-4}$. Figure~\ref{fig:model-hardware} shows a
representative subset of the detuning sweeps; overlays for all 72 curves and
the script that generates them are in the folder \texttt{model\_vs\_hardware}
of Ref.~\cite{github_repo}.

\begin{table*}[t]
\caption{RMS deviation between the measured and modeled
$\langle P_1^{(q)}\rangle_q$ for every curve of
Figs.~\ref{fig:rabi-experiment} and~\ref{fig:DetuningIQM}. Sweeps: A, $\eta$ at
$\Delta=0$; B, $\eta$ at $\Delta/2\pi=2.5$~MHz; C, $\Delta$ at $\eta=0$; D,
$\Delta$ at $\eta=0.07$. Each family was measured in separate jobs with its own native-pulse reference (UVHa on 2026-09-05; UVHs and UVHd on 2026-09-15).}
\label{tab:model-hardware}
\begin{ruledtabular}
\begin{tabular}{lcccc@{\hspace{1.5em}}c@{\hspace{1.5em}}lcccc@{\hspace{1.5em}}c@{\hspace{1.5em}}lcccc}
\multicolumn{5}{c}{UVHs family} & &
\multicolumn{5}{c}{UVHa family} & &
\multicolumn{5}{c}{UVHd family}\\
& \multicolumn{4}{c}{RMS ($\times10^{-3}$)} & & &
\multicolumn{4}{c}{RMS ($\times10^{-3}$)} & & &
\multicolumn{4}{c}{RMS ($\times10^{-3}$)}\\
\cline{2-5}\cline{8-11}\cline{14-17}
Sequence & A & B & C & D & & Sequence & A & B & C & D & & Sequence & A & B & C & D\\
\hline
PRX($\pi/2,0$) & 7.7 & 7.8 & 6.4 & 9.3 & & PRX($\pi/2,0$) & 6.2 & 4.5 & 6.0 & 7.5 & & PRX($\pi/2,0$) & 7.8 & 6.8 & 7.0 & 8.6\\
UVH5s & 5.6 & 8.7 & 9.0 & 9.3 & & UVH4a & 7.3 & 8.4 & 6.3 & 7.2 & & UVH4d & 3.5 & 3.2 & 4.8 & 3.8\\
UVH7s & 8.3 & 11.8 & 9.7 & 12.8 & & UVH5a & 14.9 & 13.1 & 14.4 & 14.6 & & UVH5d & 10.7 & 9.7 & 9.2 & 10.1\\
UVH9s & 9.1 & 7.0 & 8.9 & 7.3 & & UVH6a & 8.1 & 8.6 & 9.7 & 10.0 & & UVH6d & 5.2 & 5.9 & 6.7 & 7.6\\
UVH11s & 6.3 & 7.1 & 8.2 & 7.5 & & UVH7a & 10.4 & 10.0 & 11.8 & 11.7 & & UVH7d & 7.8 & 6.3 & 7.4 & 7.6\\
UVH13s & 10.5 & 6.9 & 9.1 & 9.2 & & UVH8a & 8.0 & 6.3 & 6.4 & 6.8 & & UVH8d & 7.2 & 6.0 & 7.5 & 8.2\\
\end{tabular}
\end{ruledtabular}
\end{table*}

\section{Full-precision phase catalogs}
\label{app:catalogs}

Tables~\ref{tab:uvh-expanded}--\ref{tab:disk-asymmetric} list the full-precision phase vectors (to 15 decimal places in units of $\pi$, modulo $2\pi$) for all three families. Tables~\ref{tab:uvh-expanded} and \ref{tab:asymmetric-sequences} give the RMS-selected palindromic ($\mathrm{UVH}N\mathrm{s}$) and unrestricted ($\mathrm{UVH}N\mathrm{a}$) sequences together with their cancelled orders, leading nonzero Taylor terms in $P_N-1/2$, and leading-order RMS. Table~\ref{tab:disk-asymmetric} gives the disk-area-selected ($\mathrm{UVH}N\mathrm{d}$) sequences obtained by the procedure of Appendix~\ref{app:disk-method} together with their accepted areas inside $\varepsilon^2+\alpha^2\leq 0.2^2$ at $|P_N-1/2|<10^{-4}$.

\begin{table*}[t]
\caption{Palindromic composite sequences. All phases are chronological, given in units of $\pi$, and reduced modulo $2\pi$. A cancelled order $r$ means that all coefficients $C_{m,n}$ with $1\le m+n\le r$ vanish. The residual column lists the leading nonzero Taylor terms in $P_N-1/2$. The quantity $R_q=[(q+1)^{-1}\sum_{m=0}^{q}C_{m,q-m}^{2}]^{1/2}$ is the root-mean-square value of all Taylor coefficients of total order $q$.}
\label{tab:uvh-expanded}
\begin{tabular}{c l l l l}
\toprule
Sequence & Cancelled & $\bm\phi/\pi$ & Residual & $R_{r+1}$ \\
& orders & &  $P_N-1/2$ & \\
\midrule

\textbf{UVH5s} & 1 & (0, 0.765119989958877, 0.891489269628071, 0.765119989958877, 0) & $-0.5\eps^2+1.47\al^2$ & 0.90 \\

UVH7s & 1 & (0, 0.195112482340514, 1.851233096839070, 1.259390971971335,  & $-0.15\eps^2-0.75\al^2$ & 0.44 \\
& &  1.851233096839070, 0.195112482340514, 0) \\

\textbf{UVH9s} & 1, 2 & (0, 0.022827539260996, 0.940833388710696, 0.919285042869124, & $2.36\eps^3-3.91\eps\al^2$ & 2.28 \\
 & &  0.445234904588416, 0.919285042869124, 0.940833388710696, & & \\
& &  0.022827539260996, 0) \\

UVH11s & 1, 2 & (0, 0.199345564765312, 1.870815547367088, 0.335950533541797, & $-0.23\eps^3-0.42\eps\al^2$ & 0.24 \\
& &  1.439862618572666, 1.279098002896504, 1.439862618572666, & & \\
& &  0.335950533541797, 1.870815547367088, 0.199345564765312, 0) \\

\textbf{UVH13s} & 1, 2, 3 & (0, 0.272086548739399, 0.375940902089311, 1.315151114522817,  & $-2.10\eps^4+9.19\eps^2\al^2$ & 4.23 \\
 & & 1.227888830275671, 0.734666999184366, 0.813165416710539, &  $+0.59\al^4$ & \\
 & &  0.734666999184366, 1.227888830275671, 1.315151114522817, \\
  & &  0.375940902089311, 0.272086548739399, 0) \\

UVH15s & 1, 2, 3 & (0, 0.007781040795701, 0.608837007484546, 0.382367235654431, & $0.63\eps^4-0.12\eps^2\al^2$ & 1.05 \\
& &  1.446307838155318, 1.627017966656973, 1.129945511601674, & $+2.26\al^4$ & \\
& &  1.322759842754867, 1.129945511601674, 1.627017966656973, & & \\
& &  1.446307838155318, 0.382367235654431, 0.608837007484546,\\
& &  0.007781040795701, 0) \\

UVH17s & 1, 2, 3 & (0, 0.154664450690443, 1.452829429870572, 1.187729279854872,& $0.03\eps^4-0.02\eps^2\al^2$ & 0.22 \\
& &  1.671981668522310, 1.411775360493531, 1.644495840075547, & $-0.50\al^4$ & \\
& &  0.905031931906627, 1.090671742984369, 0.905031931906627, & & \\
& &  1.644495840075547, 1.411775360493531, 1.671981668522310, \\
& &  1.187729279854872, 1.452829429870572, 0.154664450690443, 0) \\

\textbf{UVH19s} & 1, 2, 3, 4 & (0, 1.052926506142425, 1.783375168824407, 0.369640222798544, & $-40.48\eps^5+39.51\eps^3\al^2$ & 27.92 \\
& & 0.412479644917926, 1.583869937628916, 1.541865538875341,& $+38.45\eps\al^4$ & \\
& &  1.433654208751553, 1.859595705156834, 0.452280646373445,& & \\
& &  1.859595705156834, 1.433654208751553, 1.541865538875341, & & \\
& &  1.583869937628916, 0.412479644917926, 0.369640222798544, \\
& &  1.783375168824407, 1.052926506142425, 0) \\
\bottomrule
\end{tabular}
\end{table*}

\begin{table*}[t]
\caption{Unrestricted asymmetric composite sequences. All phases are given in units of $\pi$ and are understood modulo $2\pi$. A cancelled order $r$ means that all coefficients $C_{m,n}$ with $1\le m+n\le r$ vanish. For each pulse number, the candidate with the smallest $R_{r+1}$ found is listed, where $R_q=[(q+1)^{-1}\sum_{m=0}^{q}C_{m,q-m}^{2}]^{1/2}$ is the root-mean-square value of all Taylor coefficients of total order $q$. The residual column lists the leading nonzero Taylor terms in $P_N-1/2$.}
\label{tab:asymmetric-sequences}
\begin{tabular}{cllll}
\toprule
Sequence & Cancelled & $\bm{\phi}/\pi$ & Residual $P_N-1/2$ & $R_{r+1}$ \\
& orders &  &   \\
\midrule
UVH3a & 0 & (0, 0.732279527198770, 0.732279527198770) & $\frac{1}{3}\eps+\frac{\sqrt{5}}{3}\al$ & 0.58 \\

\textbf{UVH4a} & 1 & (0, 1.250000000000000, 1.250000000000000, 0) & $-1.66\eps^2-0.5\al^2$ & 1.00 \\

UVH5a & 1 & (0, 1.599579866630352, 1.849412641165699, 1.581257949400845, & $-0.67\eps^2+0.7\eps\al$ & 0.61 \\
& & 0.981293579891819) & $-0.42\al^2$ &  \\

UVH6a & 1 & (0, 1.401771088971677, 1.794865800930232, 1.741834080764959, & $0.01\eps^2+0.01\eps\al$ & 0.16 \\
& & 1.638255970297226, 1.070399178936981) & $-0.28\al^2$ &  \\

\textbf{UVH7a} & 1, 2 & (0, 1.014841916558260, 0.808224545349413, 0.806022135242466, & $3.98\eps^3+4.59\eps^2\al$ & 3.39 \\
& & 1.453950972116318, 1.329259793798321, 0.309152141305943) & $-2.91\eps\al^2+0.73\al^3$ &  \\

UVH8a & 1, 2 & (0, 0.411666425857071, 0.534466680547603, 0.399721510580787, & $-0.18\eps^3-0.32\eps\al^2$ & 0.19 \\
& & 0.523532215325867, 1.844635381701772, 1.953232811698746, & $+0.07\al^3$ &  \\
& & 0.320203467224521) &  &  \\

UVH9a & 1, 2 & (0, 0.342448028385300, 0.913578623529820, 0.427958393406382, & $0.14\eps^3+0.02\eps^2\al$ & 0.43 \\
& & 0.301887632784288, 0.390456305076212, 0.589450973122939, & $-0.55\eps\al^2-0.64\al^3$ &  \\
& & 0.754265807736080, 1.412080469458926) &  &  \\

UVH10a & 1, 2 & (0, 0.063768059158060, 1.914887733218733, 1.260006146126071, & $-0.02\eps^3+0.03\eps^2\al$ & 0.03 \\
& & 1.494421614715236, 1.521501533684211, 1.977259543056403, & $-0.05\eps\al^2-0.01\al^3$ &  \\
& & 1.629595196672657, 1.213980141983609, 1.566439017173330) &  &  \\

\textbf{UVH11a} & 1, 2, 3 & (0, 1.114380030878975, 1.254671532089496, 1.978466448849732, & $12.92\eps^4-4.05\eps^3\al$ & 8.00 \\
& & 1.994027134470018, 1.850233476317883, 1.465135053641849, & $+4.61\eps^2\al^2-10.48\eps\al^3$ &  \\
& & 0.009792266335108, 0.336350041765676, 1.761383365446644, & $-2.4\al^4$ &  \\
& & 1.517873140815982) &  &  \\

UVH12a & 1, 2, 3 & (0, 0.651987153129678, 1.091110877169411, 0.377661727884401, & $-6.37\eps^4+0.53\eps^3\al$ & 3.61 \\
& & 0.801954066663428, 1.573598372037418, 1.483264466153710, & $-4.08\eps^2\al^2-1.38\eps\al^3$ &  \\
& & 1.549846865108385, 0.719130357291533, 1.212409402958756, & $+2.42\al^4$ &  \\
& & 1.430766506871634, 1.875875000216430) &  &  \\

UVH13a & 1, 2, 3 & (0, 1.447609107424560, 1.201245651810576, 1.537408212459966, & $-3.69\eps^4-3.41\eps^3\al$ & 2.45 \\
& & 0.618947132949744, 0.384017908579467, 0.895369241451187, & $+1.43\eps^2\al^2-1.67\eps\al^3$ &  \\
& & 0.737100220104516, 0.294006564649491, 1.218389163269927, & $-0.22\al^4$ &  \\
& & 1.789027936337748, 1.405572130335967, 1.473153289345063) &  &  \\

UVH14a & 1, 2, 3 & (0, 1.283777235249901, 0.970430177575947, 1.112671025064070, & $-0.24\eps^4+0.23\eps^3\al$ & 0.56 \\
& & 1.825000154251827, 1.000305175714329, 0.786925753087182, & $-0.25\eps^2\al^2+0.12\eps\al^3$ &  \\
& & 0.673525482719559, 0.484931925839377, 1.372569925927471, & $+1.17\al^4$ &  \\
& & 1.418946691715356, 0.799012247891476, 1.302389572804625, &  &  \\
& & 0.921535739661209) &  &  \\

UVH15a & 1, 2, 3 & (0, 1.572527363256191, 1.489812151448334, 0.283115803467561, & $-0.11\eps^4+0.06\eps^3\al$ & 0.11 \\
& & 1.795501383478134, 1.566769722585433, 0.421687743930763, & $-0.09\eps^2\al^2+0.11\eps\al^3$ &  \\
& & 0.934099551440777, 0.498138770842979, 0.468369281738859, & $-0.16\al^4$ &  \\
& & 0.818033741396790, 1.593434599208893, 0.845311862189920, &  &  \\
& & 0.671903419770232, 0.603335994032594) &  &  \\

\textbf{UVH16a} & 1, 2, 3, 4 & (0, 0.345386128435060, 0.545597187370984, 1.692050600027500, & $2.26\eps^5-18.65\eps^4\al$ & 23.82 \\
& & 1.444207129175030, 1.172304169844668, 1.710603166637204, & $-20.65\eps^3\al^2-42.77\eps^2\al^3$ &  \\
& & 1.326814549636837, 0.661097551444804, 1.386409556455667, & $+9.59\eps\al^4+26.54\al^5$ &  \\
& & 1.706308500906706, 1.655070325651232, 0.935275621850546, &  &  \\
& & 0.802493526341175, 0.948575939204294, 1.762430537717356) &  &  \\

UVH17a & 1, 2, 3, 4 & (0, 1.223631108889748, 1.016513818377484, 1.040048035948952, & $-2.37\eps^5-38.36\eps^4\al$ & 16.39 \\
& & 0.437017737457492, 0.187656292718092, 0.185862850966377, & $-1.51\eps^3\al^2+7.44\eps^2\al^3$ &  \\
& & 1.029139061933698, 0.641265577090832, 0.673770432226321, & $+7.44\eps\al^4+4.68\al^5$ &  \\
& & 1.669473417556479, 1.854916658417331, 1.587964339222393, &  &  \\
& & 0.994958169986395, 1.117784044515758, 0.898632568663703, &  &  \\
& & 0.185339723386489) &  &  \\

UVH18a & 1, 2, 3, 4 & (0, 0.640840348883405, 0.249850146696666, 0.371744235953511, & $19.87\eps^5+0.48\eps^4\al$ & 9.57 \\
& & 0.639187653089427, 1.404604616029419, 1.117268875138878, & $-2.11\eps^3\al^2-7.59\eps^2\al^3$ &  \\
& & 0.707048382166424, 0.495446709148119, 0.893492112618972, & $-7.05\eps\al^4+6.49\al^5$ &  \\
& & 0.613560668784789, 0.766384684306747, 1.639470878795725, &  &  \\
& & 1.685711573984450, 1.659707483769996, 0.256240180715146, &  &  \\
& & 0.504965457758569, 1.256347552345928) &  &  \\

\bottomrule
\end{tabular}
\end{table*}

\begin{table*}[t]
\ContinuedFloat
\caption{Unrestricted asymmetric composite sequences (continued).}
\begin{tabular}{cllll}
\toprule
Sequence & Cancelled & $\bm{\phi}/\pi$ & Residual $P_N-1/2$ & $R_{r+1}$ \\
& orders & & & \\
\midrule

UVH19a & 1, 2, 3, 4 & (0, 0.453106412533629, 0.552664864226187, 1.923832456565637, & $5.07\eps^5+1.73\eps^4\al$ & 2.80 \\
& & 0.696971268949864, 0.272124871394242, 0.140200165548241, & $+0.14\eps^3\al^2-2.04\eps^2\al^3$ &  \\
& & 1.028644289301014, 1.040467645355595, 1.290097172662059, & $-3.69\eps\al^4+0.58\al^5$ &  \\
& & 0.002049113271574, 0.537677453030026, 0.690918142843945, &  &  \\
& & 0.494269550740770, 1.968428763596948, 0.494433099775772, &  &  \\
& & 1.094179151270766, 0.769093585119628, 1.056035258769796) &  &  \\

UVH20a & 1, 2, 3, 4 & (0, 1.119940648597961, 1.858498373709280, 1.491524458389422, & $1.57\eps^5-0.87\eps^4\al$ & 1.46 \\
& & 1.672794879646347, 0.357840099807950, 1.485123304222135, & $+0.91\eps^3\al^2-0.25\eps^2\al^3$ &  \\
& & 1.166268074438947, 0.878630239523109, 1.402390338522120, & $+1.50\eps\al^4+2.51\al^5$ &  \\
& & 1.286331272445354, 1.575738184056334, 0.441531037152340, &  &  \\
& & 0.319822585673347, 1.657555258048255, 0.226516690726005, &  &  \\
& & 1.475318943506678, 1.719251303316696, 0.038471274835437, &  &  \\
& & 1.448651965854534) &  &  \\

UVH21a & 1, 2, 3, 4 & (0, 0.227372583232115, 0.102961467906738, 1.489543242769662, & $-0.84\eps^5-0.08\eps^4\al$ & 0.46 \\
& & 1.842324551994122, 0.094079074325152, 1.048843122276944, & $+0.24\eps^3\al^2-0.42\eps^2\al^3$ &  \\
& & 0.635806552718721, 0.360323870865153, 0.757341322264230, & $+0.54\eps\al^4-0.17\al^5$ &  \\
& & 0.589294567787408, 1.507852215673591, 1.361872238114969, &  &  \\
& & 0.362549307972010, 0.539481330021202, 1.807979116395610, &  &  \\
& & 0.144217687142427, 1.857977849632974, 1.232648019739306, &  &  \\
& & 0.259812242300165, 0.221822983447216) &  &  \\

\textbf{UVH22a} & 1, 2, 3, 4, 5 & (0, 1.102124116553567, 1.415269317726482, 0.903581255456192, & $-104.25\eps^6-19.13\eps^5\al$ & 97.43 \\
& & 1.468137158540376, 1.895640721832005, 0.848262945804750, & $+175.38\eps^4\al^2+115.61\eps^3\al^3$ &  \\
& & 1.154359338149989, 0.904869120286959, 1.108832909958131, & $-100.32\eps^2\al^4-32.04\eps\al^5$ &  \\
& & 1.925074008931260, 1.697511842697524, 1.449353093241495, & $-2.7\al^6$ &  \\
& & 1.525898399342717, 1.967751205876768, 0.927216635368672, &  &  \\
& & 1.186507909626083, 0.832608163693896, 1.317819409746926, &  &  \\
& & 1.709081722618842, 1.040445949701972, 0.500730751910876) &  &  \\
\bottomrule
\end{tabular}
\end{table*}

\begin{table*}[t]
\caption{Unrestricted UVH$N$d sequences selected by the largest accepted area found for $|P_N-1/2|<10^{-4}$ inside the disk $\varepsilon^2+\alpha^2\leq 0.2^2$ (reported as a percentage of the disk area). All phases are chronological, given in units of $\pi$, and reduced modulo $2\pi$.}
\label{tab:disk-asymmetric}
\begin{tabular}{c c l r}
\toprule
Sequence & Cancelled & $\bm{\phi}/\pi$ & Area (\%) \\
 & orders & & \\
\midrule
UVH4d & 1 & (0, 1.043739065233692, 1.043739065233692, 0.587478130467384) & 1.74\\

UVH5d & 1 & (0,
1.907464355306758, 1.206283793987254, 1.589111864477368, & 2.18\\
& & 0.502903998168623) &  \\

UVH6d & 1 & (0, 1.378486246915163, 1.787025715549882, 1.723465901433954, & 5.16\\
& & 1.636480420300683, 1.057616795036141) &  \\

UVH7d & 1, 2 & (0, 1.014841916558260, 0.808224545349413, 0.806022135242465, & 6.16\\
& & 1.453950972116317, 1.329259793798319, 0.309152141305940) &  \\

UVH8d & 1, 2 & (0, 0.396841838318339, 0.500918934210419, 0.352571246153587, & 16.77\\
& & 0.456706863254206, 1.762601732102059, 1.854002437234120, &  \\
& & 0.204559832770637) &  \\

UVH9d & 1, 2 & (0, 0.384360113765652, 0.919498993399221, 0.433805285842242, & 13.09\\
& & 0.344914848432845, 0.429123621880761, 0.619932220592795, &  \\
& & 0.780972940756757, 1.433090535276531) &  \\

UVH10d & 1, 2 & (0, 0.020653185859801, 1.861285253028080, 1.178679650937458, & 16.88\\
& & 1.372315859940075, 1.416089126963439, 1.795587916435493, &  \\
& & 1.424645244913504, 0.987464904945265, 1.349740991229412) &  \\

UVH11d & 1, 2, 3 & (0, 1.258507172832455, 0.591777069400935, 0.562534457855012, & 21.37\\
& & 1.213353073681903, 0.937338359695748, 0.534567326173184, &  \\
& & 0.943265974293705, 1.208810278562174, 1.186288818230434, &  \\
& & 1.926938894828356) &  \\

UVH12d & 1, 2, 3 & (0, 0.652803920577790, 1.092752227041907, 0.379354681609514, & 22.16\\
& & 0.804017654009781, 1.576707801640583, 1.487388144002854, &  \\
& & 1.554290305140608, 0.724020912597600, 1.217945255969934, &  \\
& & 1.436995761008113, 1.882920786811993) &  \\

UVH13d & 1, 2, 3 & (0, 1.430920520774483, 1.169673814126846, 1.493508873392597, & 32.48\\
& & 0.558075675904752, 0.299440006234383, 0.795294540280898, &  \\
& & 0.631228544113234, 0.150468151151850, 1.058667744796307, &  \\
& & 1.629602391425076, 1.225776811731924, 1.286299547803573) &  \\
\bottomrule
\end{tabular}
\end{table*}

\bibliography{references}

\end{document}